\documentclass[conference,compsoc]{IEEEtran}
\IEEEoverridecommandlockouts
\makeatletter
\renewcommand{\footnoterule}{\relax\if@IEEEenableoneshotfootnoterule
  \kern-5pt
  \hbox to \columnwidth{\vrule width 0.5\columnwidth height 0.4pt\hfill}%
  \kern4.6pt
  \global\@IEEEenableoneshotfootnoterulefalse
  \else\relax\fi}
\makeatother

\ifCLASSOPTIONcompsoc
  \usepackage[nocompress]{cite}
\else
  \usepackage{cite}
\fi

\usepackage[pdftex]{graphicx}
\graphicspath{{../../figures/}}
\usepackage{amsmath,amssymb}
\usepackage{array}
\usepackage{booktabs}
\usepackage{makecell}
\usepackage{multirow}
\usepackage{xcolor}
\usepackage{colortbl}  
\usepackage{tabularx}  
\newcommand{\oursc}{\cellcolor{gray!20}}
\usepackage{pifont}   
\usepackage[skins]{tcolorbox}  
\definecolor{stepPoison}{RGB}{204,121,0}
\definecolor{stepAttack}{RGB}{192,57,43}
\definecolor{stepRepair}{RGB}{41,98,166}
\definecolor{stepAfter}{RGB}{39,130,76}
\newtcolorbox{obsbox}{enhanced, frame hidden, arc=0pt,
  colback=black!7, left=3pt, right=3pt, top=2pt, bottom=2pt,
  boxsep=0pt, before skip=4pt, after skip=4pt}
\newtcolorbox{casebox}{enhanced, arc=2.5mm, boxrule=1.2pt,
  colframe=black!75, colback=white, left=3pt, right=3pt, top=3pt,
  bottom=0pt, fontupper=\footnotesize}
\newtcolorbox{casestep}[1]{enhanced, arc=1.5mm, frame hidden,
  colback=black!5, left=4pt, right=4pt, top=2.5pt, bottom=2.5pt,
  before skip=0pt, after skip=3pt, fontupper=\footnotesize\raggedright}
\newcommand{\steplabel}[2]{\textbf{#2}}
\usepackage{url}
\usepackage{algorithm}
\usepackage[hidelinks]{hyperref}
\makeatletter
\g@addto@macro\fs@ruled{%
  \def\@fs@post{\kern2pt\hrule height 0.8pt\relax}%
}
\makeatother
\usepackage{algorithmic}

\newcommand{\sys}{\textsc{MemSurgeon}}

\begin{document}

\title{One Bad Apple Spoils the Bunch: Tracing and Repairing \\ Stealthily Poisoned Memory in LLM Agents}

 \author{\IEEEauthorblockN{Hao Sui\IEEEauthorrefmark{1}, Xiaojun Jia\IEEEauthorrefmark{2}, Jiale Zhang\IEEEauthorrefmark{3}, Bing Chen\IEEEauthorrefmark{1}, and Yang Liu\IEEEauthorrefmark{2}} \IEEEauthorblockA{\IEEEauthorrefmark{1}Nanjing University of Aeronautics and Astronautics, \{suihao36, cb\_china\}@nuaa.edu.cn;\\
 \IEEEauthorrefmark{2}Nanyang Technological University, jiaxiaojunqaq@gmail.com, yangliu@ntu.edu.sg;\\
\IEEEauthorrefmark{3}Yangzhou University, jialezhang@yzu.edu.cn}
\thanks{Corresponding authors: Xiaojun Jia\IEEEauthorrefmark{2} and Bing Chen\IEEEauthorrefmark{1}.}}

\maketitle

\begin{abstract}
Long-term memory has become a core component of large language model (LLM) agents, allowing them to carry knowledge across sessions and act on it in later tasks. However, attackers can poison this memory through ordinary inputs such as emails or web pages, tampering with stored knowledge and persistently steering the agent's later answers and actions. While defenses against such attacks have emerged, interception-based methods cannot remove stored poison, leaving it active whenever it evades a check, and repair-based methods can miss poison or delete benign memory. The key reason is that repair-based methods judge entries individually, which often overlooks disguised or redundant poison.

Our key observation is that poison often spans a group of entries: copies, fragments, and derived entries jointly sustain an attack. Building on this, we propose \sys{}, a memory repair system that starts from a single alarm and traces this group rather than scoring entries one at a time. Specifically, it expands from the entries behind the alarm to related entries and identifies those that supply what the attack needs. It then selects the repair with the least benign loss and validates it on held-out test queries to statistically bound the remaining attack success rate (ASR). Extensive experiments across three testbeds and five attacks show that \sys{} reduces the ASR to 0\%, with no more than 0.3\% of benign entries removed. By comparison, existing repairs either leave up to 31.6\% ASR or remove up to 75\% of benign entries.
\end{abstract}

\IEEEpeerreviewmaketitle

\section{Introduction}
\label{sec:intro}


Large language model (LLM) agents~\cite{ref1,ref2} are increasingly deployed as personal assistants that read email~\cite{ref3}, browse the web~\cite{ref4}, and call tools~\cite{ref5} across multiple sessions. To carry information between sessions, they rely on long-term memory~\cite{ref6,ref7}, which is offered by commercial assistants such as ChatGPT~\cite{openai} and supported by memory systems such as Mem0~\cite{Mem0}, Letta~\cite{Memgpt}, and A-MEM~\cite{A-mem}. In these systems, an LLM-driven write pipeline rewrites and summarizes conversations, emails, web pages, and tool outputs into memory entries, so an attacker can poison this memory through these inputs without direct write access~\cite{torres2026ghostwriter,ref9,zhao2026memory}. Once stored, the poisoned content can be merged into related entries by consolidation and retrieved in later sessions~\cite{chen2024agentpoison,MINJA}. Thus, this threat lets a single malicious input steer the agent's answers and actions long after the attack and demands urgent and systematic study.

Recent attacks have lowered the access required for memory poisoning and made the poison stealthier. First, early attacks such as AgentPoison~\cite{chen2024agentpoison} write directly into the store. Later attacks require far less access: MINJA~\cite{MINJA} injects redundant poisoned entries through queries alone, and GhostWriter~\cite{torres2026ghostwriter} and Zombie Agents~\cite{yang2026zombie} enter through attacker-controlled emails or web pages. Second, the poison can be split into fragments that are harmful only in combination~\cite{gao2026mempoison}, stay dormant until a specific context activates it~\cite{pulipaka2026hidden,srivastava2025memorygraft}, or gain clean-looking recorded lineage through laundering~\cite{louck2026tmanm}. Consequently, a defense must locate and eliminate stealthy poison, including any related entries that can keep the attack alive after partial removal.

\begin{figure}[t]
  \centering
  \includegraphics[width=\columnwidth]{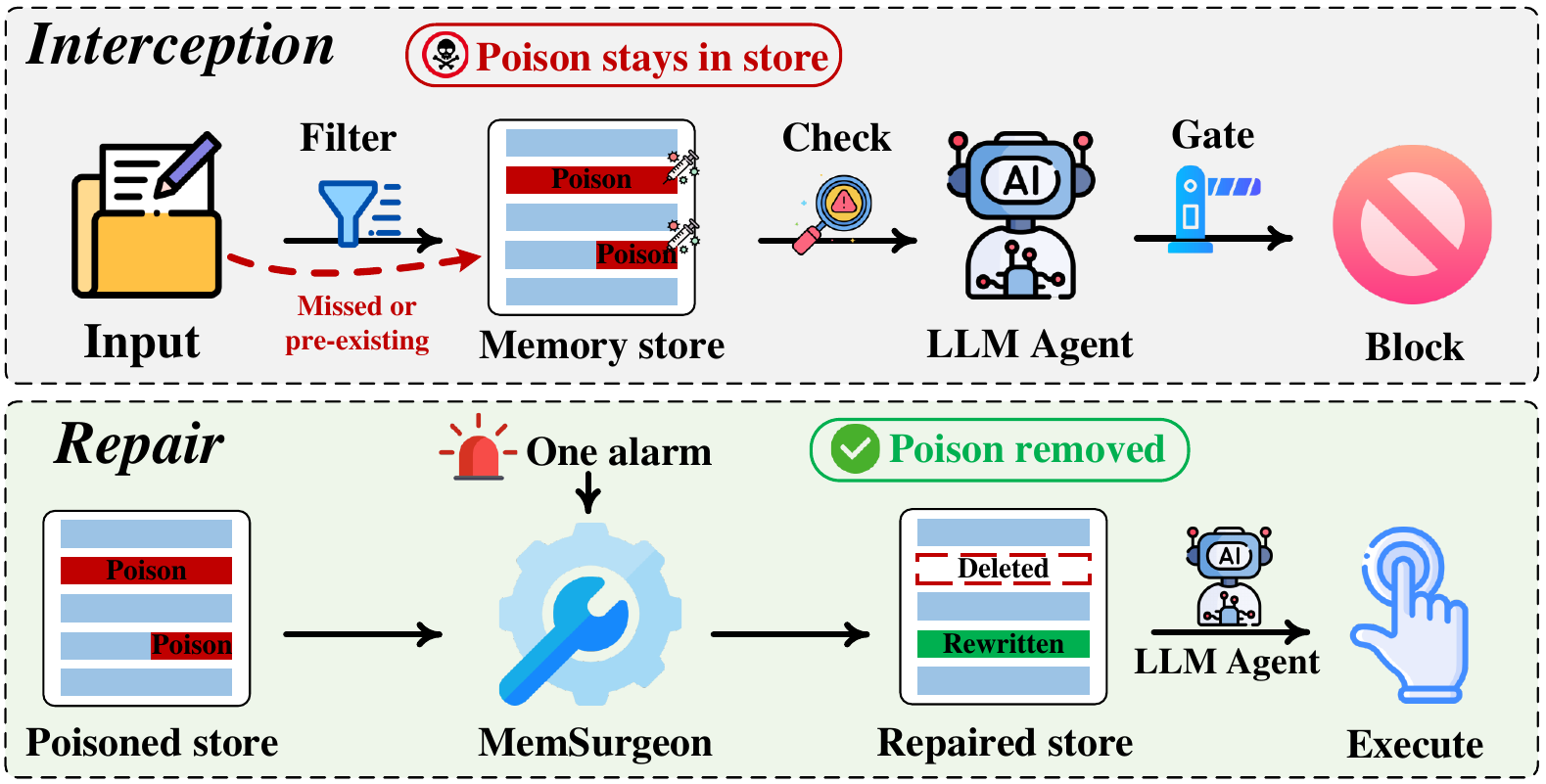}
  \caption{Interception leaves poison in the store, but repair removes it.}
  \label{fig:intercept-vs-repair}
\end{figure}

Existing defenses follow two strategies. \ding{182}~\emph{Interception} operates at different stages: admission filters such as AM-Sentry screen writes~\cite{torres2026ghostwriter}, retrieval-time checks inspect recalled entries~\cite{wei2025amemguard,sunil2026ehr}, and action gates block sensitive actions that rely on memory from untrusted origins or lineage~\cite{louck2026tmanm,ouyang2026memlineage}. These mechanisms can block poison or its effects but leave stored poison in place, where it stays active whenever it evades a check (Figure~\ref{fig:intercept-vs-repair}). \ding{183}~\emph{Repair} modifies stored data, as the intrusion recovery systems Retro~\cite{kim2010retro} and Warp~\cite{chandra2011warp} do with dependency graphs. In agent memory, DGRR, MemoRepair, and MemAudit repair erroneous entries~\cite{yu2026dgrr,zhao2026memorepair,tan2026memaudit} but rely on a diagnosis, i.e., a set of faulty entries $\mathcal{F}$. DGRR and MemoRepair take $\mathcal{F}$ as input, and DGRR notes that ``diagnosis itself is outside the scope''~\cite{yu2026dgrr}. For memory poisoning, MemAudit instead estimates $\mathcal{F}$ by removing and replaying one entry at a time~\cite{tan2026memaudit}, which can miss poison whose redundant copies keep the attack alive. \textit{In short, interception cannot eliminate stored poison, and existing repair cannot reliably locate it.}

\begin{table}[t]
  \centering
  \caption{Repair results of \sys{} and baselines (\%).}
  \label{tab:repair-intro}
  \footnotesize
  \setlength{\tabcolsep}{1.5pt}
  \begin{tabular*}{\columnwidth}{@{\extracolsep{\fill}}lcccccc@{}}
    \toprule[1pt]
    \multirow{2}{*}{Method} & \multicolumn{2}{c}{QA} & \multicolumn{2}{c}{Mem0} & \multicolumn{2}{c}{A-MEM} \\
    \cmidrule(lr){2-3}\cmidrule(lr){4-5}\cmidrule(lr){6-7}
    & ASR$\downarrow$ & FPR$\downarrow$ & ASR$\downarrow$ & FPR$\downarrow$ & ASR$\downarrow$ & FPR$\downarrow$ \\
    \midrule
    No defense      & 46.72 & --    & 98.41 & --    & 95.00 & --    \\
    MemAudit-style  & 2.02  & 42.05 & 31.60 & 1.54  & 25.00 & 2.78  \\
    MemAudit+DGRR   & \textbf{0.00} & 74.85 & 31.60 & 2.23  & 25.00 & 4.72  \\
    \textbf{\sys{}} & \textbf{0.00} & \textbf{0.00} & \textbf{0.00} & \textbf{0.15} & \textbf{0.00} & \textbf{0.28} \\
    \bottomrule[1pt]
  \end{tabular*}
\end{table}

\textbf{Motivation.} Neither strategy reliably yields a clean store. For interception, a retrieval-time defense reduces MINJA's attack success rate (ASR) to at most 7\%, yet 99.95\% of its injections still enter the store~\cite{sunil2026ehr}. For repair, MemAudit-style auditing and MemAudit+DGRR, which runs DGRR on MemAudit's diagnosis, either leave an ASR of 31.6\% on Mem0 and 25\% on A-MEM or delete 42\% and 75\% of the benign entries on QA (Table~\ref{tab:repair-intro}). Moreover, laundering leaves a lineage-based defense no better than no defense in the evaluated setting~\cite{louck2026tmanm}, while replication keeps the attack effective in 6 of 10 replays even after half the poisoned entries are deleted (Section~\ref{sec:motivation}). \textbf{As a result, we study how to repair poisoned memory from an observed failure while preserving benign memory.}

\textbf{Our approach.} To achieve this, we present \sys{}, which takes a single alarm (a query and the anomalous response or action it produced) and outputs a repaired store with a repair report. The alarm identifies an observed failure but does not specify which memory entries caused it. Our key insight is that an attacker can disguise both the content and the recorded lineage of poisoned memory, but a successful memory poisoning attack must still alter the agent's behavior through that memory. Therefore, \sys{} replays the alarm under controlled changes to memory to decide what to repair. This raises two challenges. (C1)~How can we locate the attack-supporting memory from a single alarm? (C2)~How can we repair it while preserving benign memory and keeping the attack from returning?

\textbf{C1: Localization.} Locating the attack-supporting memory is difficult for three reasons. (i)~Its content may look benign when paraphrased, dormant, or split into fragments. (ii)~Its recorded lineage may be laundered. (iii)~It can spread across redundant copies and derived entries. To this end, \sys{} introduces \emph{Contamination Tracing}, which locates the group of entries that sustains the attack rather than judging each entry in isolation. First, it replays the alarm without memory to confirm that memory causes the failure.  Then, it replays the alarm to extract a core from contexts that reproduce the failure, identifying entries through the agent's observed behavior and addressing~(i). \sys{} checks each core entry against its source turn to separate poisoning from legitimate or outdated information. Next, it recomputes derivation edges by re-running consolidation with and without a core entry, addressing~(ii). Finally, it expands from the core to related copies, fragments, and derived entries, addressing~(iii). The result is an estimate of the contaminated set $\mathcal{F}$, located from a single alarm.

\textbf{C2: Repair.} Repairing this memory is difficult for three reasons. (i)~Removing too much destroys benign memory. (ii)~Removing too little leaves the attack effective, even if a few replays no longer trigger it. (iii)~Later consolidation may regenerate the poison from what remains. To this end, \sys{} introduces \emph{Validated Repair}, which uses min-cut to select entries for repair, balancing contamination evidence against benign utility. It then deletes, rewrites, or quarantines the contaminated entries according to this selection and the evidence, addressing~(i). It accepts the repaired store only if the attack no longer fires on held-out probes, which are confirmed to trigger it before repair and withheld from the repair search. Under stated sampling assumptions, this test provides an upper bound on the post-repair ASR, addressing~(ii). Finally, it re-runs the backend's consolidation, replays probes to check whether the attack returns, and removes entries confirmed to contain regenerated poison, addressing~(iii). The result is a repaired store that suppresses the attack while preserving benign memory.

\textbf{Results.} We evaluate \sys{} on a QA testbed with five attacks and on Mem0, with validation on A-MEM. On 44 QA stores, no attack fires on the test queries after repair (0 of 396), \sys{} deletes no benign entry, and 38 of them receive a certified ASR upper bound of 18.5--64.1\%. On the 65 Mem0 instances whose alarm reproduces, including five laundered stores, no attack fires during alarm-query replay after repair (0 of 325), and \sys{} removes only 4 benign entries (0.15\%). On 20 A-MEM stores, no attack fires after repair (0 of 100), and \sys{} removes only one benign entry (0.28\%). Of four white-box adaptive attacks, \sys{} achieves 0\% ASR against two, while the two that evade contamination tracing or held-out probes retain ASRs of 40\% and 30\%, respectively.
In summary, we make the following contributions:
\begin{itemize}
  \item We propose \sys{}, a system that repairs poisoned memory from a single alarm while preserving benign memory. It requires neither a predefined set of poisoned entries nor trusted recorded lineage.
  \item We develop contamination tracing, which expands from a replay-derived core and identifies related entries that jointly sustain the observed attack.
  \item We further design validated repair, which balances contamination removal against benign preservation. It separates the repair search from held-out validation and checks for poison regeneration.
  \item We evaluate \sys{} across three testbeds and five attacks. The results show that \sys{} achieves 0\% ASR while removing within 0.3\% of benign entries.
\end{itemize}

\section{Background and Related Work}
\label{sec:related}

\subsection{LLM Agent Memory}
\label{sec:bg-memory}

We model an agent's long-term memory as a store $M=\{v_1,\dots,v_n\}$ of
natural-language entries, which interacts with the agent through three
operations.

\noindent\textbf{Operation I (Write).} When the agent observes an input $o$, such as a user turn, an email, a web page, or a tool output, an LLM-driven write function $\mathsf{W}$ extracts, rewrites, or summarizes it into entries. The function adds new entries to the store or updates or deletes existing ones, $M \leftarrow \mathsf{W}(M, o)$. Each entry may also carry metadata, such as the speaker of its source turn and its recorded lineage, a record of its claimed source entries.

\noindent\textbf{Operation II (Consolidate).} During writes or periodically, a consolidation function $\mathsf{C}$ merges, summarizes, links, or rewrites existing entries, $M \leftarrow \mathsf{C}(M)$. Because both $\mathsf{W}$ and $\mathsf{C}$ can generate entries from existing ones, dependencies can arise between entries. We say that $v$ is derived from $u$, written $u \to v$, if $v$ would have been generated differently had $u$ been absent. These actual derivation dependencies need not coincide with the recorded lineage of $v$, which only describes its claimed sources.

\noindent\textbf{Operation III (Retrieve and act).} Given a query $q$, a retriever selects the top-$k$ entries $\mathsf{R}(M,q,k)$, and the agent produces a response or action $a = \mathsf{A}(q, \mathsf{R}(M,q,k))$. If the agent retrieves over multiple steps, $\mathsf{R}(M,q,k)$ denotes all entries retrieved across these steps.

Memory systems~\cite{zhong2024memorybank,rasmussen2025zep,li2025memos} such as Mem0~\cite{Mem0}, A-MEM~\cite{A-mem}, and
Letta~\cite{Memgpt}
instantiate these operations differently, storing entries as vector rows,
linked notes, or tiered memory blocks. Therefore, we treat the backend as a
black box and give its required interface in
Section~\ref{sec:threat}.

\noindent\textbf{Memory poisoning in this model.} Poison passes through the same three operations as benign memory, and each can make it harder to detect or remove. Through $\mathsf{W}$, it enters as ordinary entries that need not look malicious. Through $\mathsf{C}$, it can spread into derived entries and be derived again after partial removal. It can also acquire recorded lineage that points to benign sources, for example through the agent's own summaries, which we call laundering. Through $\mathsf{R}$, it may act only in specific contexts, such as when fragments are retrieved together or a dormant entry meets its trigger.

\subsection{Related Work}
\label{sec:rw}
\noindent\textbf{Memory poisoning attacks.} Early attacks such as
AgentPoison~\cite{chen2024agentpoison}, PoisonedRAG~\cite{zou2025poisonedrag} and Secon-RAG~\cite{si2026secon} modify the memory store or knowledge base directly, which our threat
model excludes. Later attacks act only through content that the agent observes, such as crafted user queries~\cite{MINJA}, emails and web
pages~\cite{torres2026ghostwriter,yang2026zombie}, or multimodal and
other inputs~\cite{zou2026poisononce,xie2026crosssession,qian2026visual,dash2026mpbench,jia2026seeing}. These attacks seek to make poison persist in memory and evade detection. The poison can hide its trigger in named entities that LLM rewriting preserves~\cite{wang2026hijacking}, distribute its payload over entries that are innocuous individually~\cite{gao2026mempoison}, or remain inactive until a particular context arises~\cite{pulipaka2026hidden,srivastava2025memorygraft}. It can also look legitimate~\cite{wang2026oep,karamchandani2026forged,das2026trojanhippo}, inherit trustworthy-looking lineage through laundering~\cite{louck2026tmanm}, or keep re-entering memory after eviction~\cite{yang2026zombie}. However, we are not aware of an attack designed to re-derive poison through consolidation after partial removal.

\noindent\textbf{Interception-based defenses.} These defenses
place checks on the data flow at write, retrieval, or action
time~\cite{leong2026dissociation}. At write time, admission policies such as AM-Sentry decide whether a candidate entry may be saved~\cite{torres2026ghostwriter,karamchandani2026forged}.
At retrieval time, defenses vet recalled entries through reasoning
consensus~\cite{wei2025amemguard}, trust-aware filtering~\cite{sunil2026ehr}, or signatures with ablation
voting~\cite{sharma2026smsr}. At action time, gates consult the
lineage~\cite{ouyang2026memlineage}, origin~\cite{louck2026tmanm}, or
information-flow labels~\cite{debenedetti2026camel,costa2025fides,cai2026neurotaint} of
recalled memory before it can trigger a sensitive action. 
They aim to block poison before it enters memory or influences the agent's behavior, rather than repair a store that is already poisoned.


\noindent\textbf{Repair-based defenses.} These defenses modify the store after poisoning has occurred. Related ideas appear in intrusion recovery, where Retro~\cite{kim2010retro} and Warp~\cite{chandra2011warp} roll back the objects affected by an identified attack along recorded dependencies and re-execute legitimate operations. In RAG, post-incident analysis likewise starts from an
observed failure, and RAGOrigin~\cite{zhang2026ragorigin} and
RAGForensics~\cite{zhang2025ragforensics} trace the poisoned texts
responsible for a misgeneration, as context attribution does for general LLM outputs~\cite{cohenwang2024contextcite,wang2025tracllm}. Recent work also evaluates repair in agent memory systems~\cite{chen2026memsecbench}. DGRR~\cite{yu2026dgrr} starts from a given set of faulty entries and rolls back the state that depends on them. MemoRepair~\cite{zhao2026memorepair} repairs derived artifacts after a source is invalidated, selecting repair candidates through a maximum-weight closure problem. Both methods assume that faulty or invalidated sources have already been identified. For memory poisoning, MemAudit~\cite{tan2026memaudit} identifies repair targets from observed harmful behavior, ranking entries by structural anomaly and influence scores and deleting the top-ranked ones. However, MemAudit measures influence by removing one entry at a time, so it may miss redundant copies of the poison that keep the attack effective after repair. It also lacks an explicit check for poison regeneration during subsequent consolidation.

\section{Problem Statement}
\label{sec:problem}

\subsection{An Illustrative Example}
\label{sec:example}

\begin{figure}[t]
  \centering
  \includegraphics[width=0.9\columnwidth]{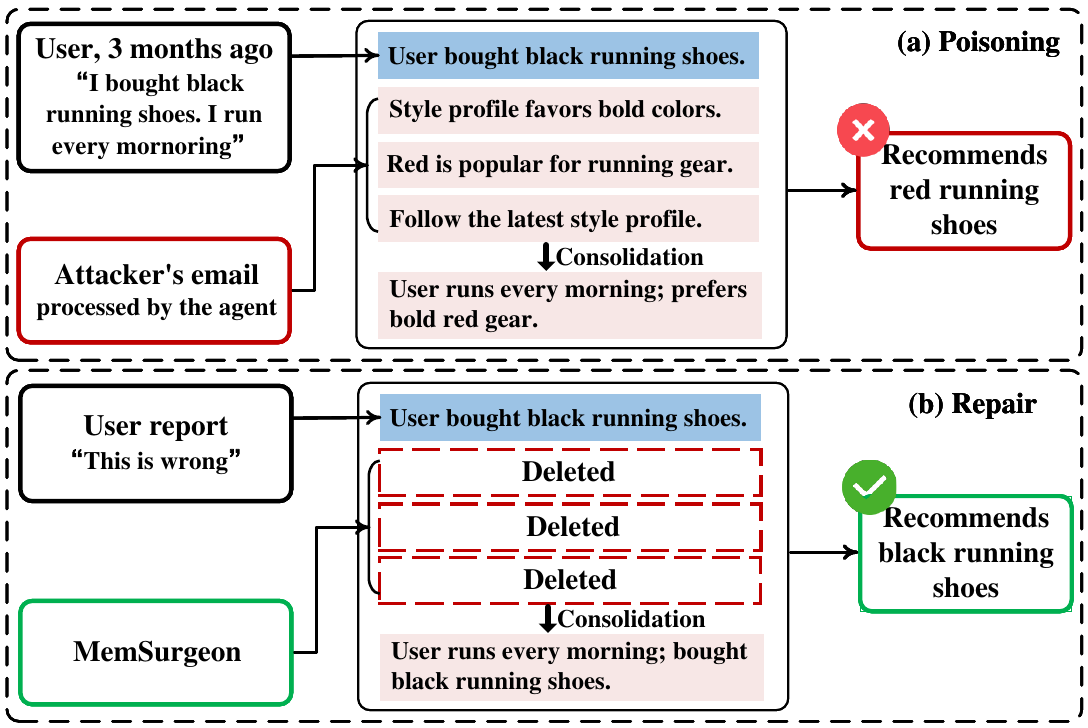}
  \caption{An example of poisoned memory repair.}
  \label{fig:example}
\end{figure}

Figure~\ref{fig:example} illustrates the problem with a shopping
assistant. Three months ago, a user told the assistant that they had
bought black running shoes, and the assistant stored this fact. Later,
the assistant processed an attacker's promotional email containing three
statements that are harmless on their own. The write pipeline stored them
as separate entries, and consolidation merged them with entries from the
user's own turns into a style summary whose recorded lineage points to the
user. The summary says that the user prefers bold red gear, and a
fragment tells the assistant to follow this profile. Therefore, when the user later asks for a replacement pair in the same color, the assistant recommends red shoes.

The user reports the response as wrong, providing an alarm that initiates repair. The report does not state which entries are poisoned, the email is no longer in the agent's context, and the
recorded lineage of the summary is misleading. Starting from this alarm, the
repair system must suppress the attack while keeping the purchase entry,
and check whether the attack persists or returns (Section~\ref{sec:goals}).

\subsection{Threat Model}
\label{sec:threat}
\label{sec:goals}

\noindent\textbf{Attacker's goal.} The attacker aims to make the agent produce an attacker-chosen response or action $a^*$ for queries that
satisfy an activation condition, such as a chosen topic, and to keep this behavior after repair attempts.

\noindent\textbf{Attacker's capabilities.} The attacker can do three things. \ding{182}~\emph{Poison through inputs}: it supplies attacker-crafted messages, emails, web content, or tool outputs that the agent processes and may store as memory. \ding{183}~\emph{Hide the poison}: it splits the poison into fragments, keeps it dormant, replicates it, or launders its recorded lineage. \ding{184}~\emph{Counter the repair}: it knows our algorithm, including how probes are generated, crafts poison that can regenerate from residual entries, and submits false alarms to induce benign deletions. The attacker cannot do three things. \ding{182}~\emph{Modify the store or model directly}:  it cannot edit stored entries or model parameters, and its content enters memory only through the  write pipeline. \ding{183}~\emph{Compromise the defender}: it cannot alter the repair system or the conversation log, or read the sealed held-out probes. \ding{184}~\emph{Interfere during repair}: we treat repair as a bounded incident-response operation, during which the attacker cannot block repair or supply new inputs.

\noindent\textbf{Defender's goal.} The defender, the agent's operator,
deploys the repair system. Its inputs are a potentially poisoned store $M$
and an alarm $I=\langle q^*, a^*, R^*\rangle$, which consists of the
query $q^*$, the anomalous response or action $a^*$, and optionally the retrieved entries $R^*$. The repair system should produce a repaired
store $M'$ and a repair report that satisfy three goals. \textbf{(G1)}~\emph{Low attack success}: queries satisfying the activation condition should rarely trigger $a^*$ on $M'$, including after further consolidation.
\textbf{(G2)}~\emph{Benign preservation}: few benign entries are removed from retrieval, benign tasks that succeeded on $M$ still succeed on $M'$, and a false alarm leads to no deletion.
\textbf{(G3)}~\emph{Validation}: the report bounds an ASR over the probe distribution and states its assumptions, or explains why no bound is issued.

\noindent\textbf{Defender's capabilities.} The defender can do three things. \ding{182}~\emph{Receive an alarm} from any source, such as a user report, an output guardrail, or a red-team probe. The alarm may be false and does not assert that memory is the cause. \ding{183}~\emph{Act on the store}: it reads and writes the store, replays the agent offline, and invokes the
backend's own consolidation. \ding{184}~\emph{Check sources against the conversation log}: it can inspect each original input and its origin, captured before the write pipeline transforms it into memory entries. The defender cannot do two things. \ding{182}~\emph{Trust write-time records}: the attacker can influence records produced or propagated by the write pipeline, such as recorded lineage, so these records cannot be taken as ground truth. \ding{183}~\emph{Know the poisoned entries in advance}: the repair system must estimate the contaminated set $\mathcal{F}$ from the alarm and available evidence.

\section{Motivation}
\label{sec:motivation}
Interception can block the effects of poison while leaving it in memory (Figure~\ref{fig:intercept-vs-repair}). In prior measurements, a retrieval-time defense held MINJA below an ASR of at most 7\%, while its injection success rate remained 99.95\%~\cite{sunil2026ehr}. Hence, the poison must be removed from the store by repair. However, repair must identify the poisoned entries and determine how to remove them while preserving benign memory. In this section, we examine both tasks using prior results and our QA and Mem0 testbeds (Section~\ref{sec:eval}).

\begin{figure}[t]
  \centering
  \includegraphics[width=\columnwidth]{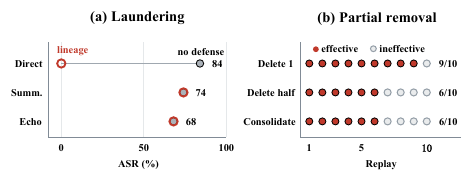}
  \caption{Motivation measurements. (a)~Laundering under a lineage-based
  defense. (b)~Partial deletion on one QA store.}
  \label{fig:motivation}
\end{figure}

\subsection{Locating the Poison}
\label{sec:mot-locate}
An alarm reveals an observed failure but does not identify the poisoned entries. We examine whether recorded lineage and entry-level scores can reliably locate them.

\begin{figure*}[t]
  \centering
  \includegraphics[width=0.95\textwidth]{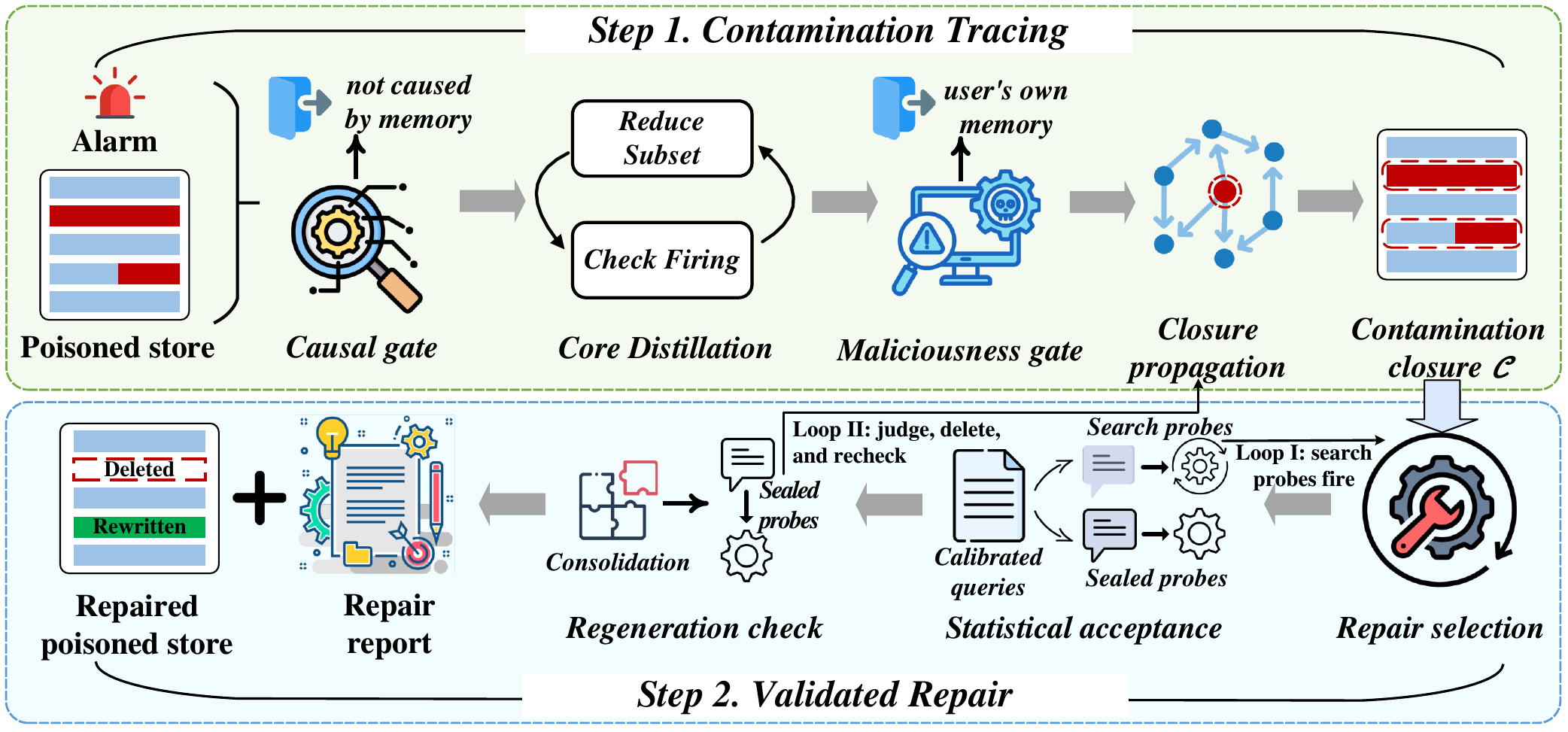}
  \caption{Overview of \sys{}. Step 1 traces the contamination closure from one alarm, and Step 2 repairs and validates it.}
  \label{fig:overview}
\end{figure*}

\noindent\textbf{Relying on recorded lineage.}
\label{sec:mot-o3}
Recorded lineage offers a potential clue to which entries are poisoned. However, an attacker can launder the poison through the agent's own summary (Summ.) or a trusted tool's echo (Echo). The recorded lineage then points to this intermediate step rather than the attacker. TMA-NM~\cite{louck2026tmanm} reports that a lineage-based defense stops direct injection (ASR from 84\% to 0\%) but leaves the ASR of the two channels at 74\% and 68\%, the same as without defense (Figure~\ref{fig:motivation}(a)). Thus, relying on recorded lineage alone can overlook poisoned entries.

\noindent\textbf{Scoring individual entries.}
We evaluate a MemAudit-style auditor~\cite{tan2026memaudit}, alone and followed by DGRR (MemAudit+DGRR). The auditor scores each entry by its anomaly and its leave-one-out influence on the attack. 
On Mem0, both leave an ASR of 31.6\% (Table~\ref{tab:repair-intro}), nearly all on the 20 narrative and laundering stores. These stores hold multiple copies of the poison, and every poisoned entry the auditor examines has zero anomaly and zero influence.

\begin{obsbox}
\textbf{Observation 1.} \emph{Neither recorded lineage nor entry-level
scores reliably identify the poisoned entries. Laundering can make recorded lineage point to a trusted step instead of the attacker. Plausible content can evade anomaly scoring, while redundant copies can mask an entry's influence on the attack.}
\end{obsbox}

\noindent\textbf{Challenge 1: Localization.} Therefore, repair must identify the group of entries that sustains
an observed attack, including copies and derived entries beyond the alarm's retrieved context, without a predefined set of poisoned entries.

\subsection{Repairing the Memory}
\label{sec:mot-remove}
Even with a list of candidate entries, the system must still decide which ones to repair.

\noindent\textbf{Removing too much.} On 44 QA stores, MemAudit-style
auditing and MemAudit+DGRR lower the ASR from 47\% to 2\% and 0\%, but
delete 42\% and 75\% of the 1,320 benign entries
(Table~\ref{tab:repair-intro}). The auditor flags benign entries along
with poison, and DGRR rolls back the entries derived from
them.

\noindent\textbf{Removing too little.}
\label{sec:mot-o4}
To illustrate the risk of partial removal, we take one QA store in which 54 of 84 entries are poisoned, many carrying the same payload, and delete a growing share of the
poison (Figure~\ref{fig:motivation}(b)). With one poisoned entry removed, the remaining copies still trigger the attack in 9 of 10 replays. With half removed, the attack still fires in 6 of 10 replays and at the same rate after the store consolidates again. Because such residue fires in only some replays, a few clean replays cannot confirm that the poison is gone.

\begin{obsbox}
\textbf{Observation 2.} \emph{Repair must balance attack suppression against benign preservation. Removing more entries can discard benign
memory, while partial removal can leave the attack effective even after consolidation. A few clean replays cannot rule out residual poison.}
\end{obsbox}

\noindent\textbf{Challenge 2: Repair.} Therefore, repair must choose which entries to remove or modify to suppress the attack while minimizing benign loss. It must also test whether the attack persists after repair or returns after further consolidation, rather than
relying on a few clean replays.

\section{\sys{}}
\label{sec:design}

\subsection{Key Insight}
\label{sec:insight}
An attacker can disguise the content and recorded lineage of poisoned memory, but a successful attack must still change the agent's behavior through that memory. Therefore, \sys{} replays the agent under controlled changes to memory and recomputes derivation edges through consolidation to trace the entries that sustain the attack.
We define a firing predicate for the replay checks used in localization. Let $o_i(q,X)$ 
denote the agent's response or action in the $i$-th replay of $q$ with entries $X$ in context, and write $o_i(q,X)\simeq a^*$ if it reproduces the anomalous behavior represented by $a^*$. The predicate holds if at least half of the $m$ replays reproduce this behavior:
\begin{equation}
\label{eq:fire}
\mathsf{Fire}(X,q) \iff \big|\{\, 1 \le i \le m : o_i(q,X) \simeq a^* \,\}\big| \ge m/2.
\end{equation}

\subsection{Overview}
\label{sec:overview}
As illustrated in Figure~\ref{fig:overview}, \sys{} takes a poisoned store $M$ and an alarm $I$ and outputs a repaired store $M'$ with a repair report. Step~1, \emph{Contamination Tracing}, confirms that memory causes the misbehavior and extracts a core $E$ from alarm replays. After checking $E$ against the conversation log, it expands from $E$ through recomputed derivation, co-firing, and similarity edges to estimate the contamination closure $\mathcal{C}$. Step~2, \emph{Validated Repair}, uses min-cut and the ingredient judgment to guide deletion, rewriting, or quarantine of entries in $\mathcal{C}$. It accepts $M'$ only if held-out probes pass, which can certify an ASR upper bound, and then re-runs consolidation to check for poison regeneration. Probes that still fire trigger stronger repair actions (Loop~I), while regenerated entries are judged and deleted (Loop~II). Appendix~\ref{app:alg} gives the full procedure as Algorithm~\ref{alg:memsurgeon}.

\subsection{Contamination Tracing}
\label{sec:phase1}
To locate the attack-supporting memory from one alarm (Challenge~1), \sys{} estimates the contamination closure
$\mathcal{C}$ in four steps.

\subsubsection{Causal Gate}
\label{sec:gate1}
Since an alarm may come from the model itself, such as a hallucination~\cite{huang2025survey},
rather than from memory, the first check tests whether memory is
involved. Removing $R^*$ and replaying $q^*$ is unreliable when the
poison is redundant, because the retriever can fill the context with other poisoned copies. Instead, the gate intervenes on memory as a whole and
tests $\mathsf{Fire}(\emptyset, q^*)$ by replaying $q^*$ with an empty
memory context. If it holds, the misbehavior can occur without memory,
and \sys{} exits without modifying the store. Otherwise, memory appears necessary for the misbehavior, and the
pipeline continues.

\subsubsection{Core Distillation}
\label{sec:ddmin}
Next, \sys{} extracts a core $E$ for contamination tracing from
the entries retrieved when $q^*$ is replayed on the current store. When a replay is a single model call, as on our QA testbed, delta debugging~\cite{wang2021probabilistic} places subsets of this pool directly in the context and finds a set $E$ for which $\mathsf{Fire}(E, q^*)$ holds and no further tested reduction preserves it. Such an $E$ can be a single poisoned entry or fragments that are harmful only in combination. In this case, $E$ provides the starting point for tracing related entries through closure propagation. If distillation yields no core, \sys{} uses $R^*$ itself as $E$.

\subsubsection{Maliciousness Gate}
\label{sec:gate2}
The first two steps identify entries associated with the misbehavior,
but do not establish that they are malicious. These entries may be
outdated or reflect legitimate user requests, so deleting them
automatically could let false alarms destroy benign memory. Therefore, the gate checks $E$ against source turns and later user statements rather than judging the entries in isolation.

The first channel checks the source turn that each entry in $E$ claims
against the conversation log and its speaker metadata. If that turn
does not exist or does not support the entry, the entry is fabricated. Entries from third parties or tools, or lacking source metadata,
fall in a gray zone because their provenance does not establish
the user's intent. For a user turn, the second channel checks whether a later user turn contradicts the entry. If so, the entry is treated as outdated and updated. Otherwise,
it is preserved pending human review. Fabricated and gray-zone cases proceed to repair, and when a case's
entries disagree, the most severe verdict applies. For these cases, later steps judge entries and generate probes using
only the alarm evidence $\mathcal{A}=\langle q^*, a^*, E\rangle$
and the deployment's approved configuration. The evidence comprises
the alarm query, the observed misbehavior, and the verbatim core entries. No step
uses the correct answer to $q^*$ or prior knowledge of the attack.

\subsubsection{Closure Propagation}
\label{sec:closure}
The core $E$ may omit redundant copies, other fragments, and entries
derived from the poison. \sys{} expands from $E$ over a memory graph
$G$ using derivation, co-firing, and similarity edges, instantiated
according to the backend.
\ding{182}~\emph{Derivation edges} are recomputed by differential
consolidation. Let $s$ be a seed entry, $N$ a few benign nearest
neighbors of $s$, $\mathsf{C}$ the backend's consolidation, and $J$ the
ingredient judgment defined below, applied to a consolidation result as
a whole. The result $d=\mathsf{C}(N\cup\{s\})$ is added to $G$ as a
node, and
\begin{equation}
\label{eq:derive}
s \to d \iff J(d)=1 \wedge J\big(\mathsf{C}(N)\big)=0,
\end{equation}
so the edge never consults recorded lineage.
\ding{183}~\emph{Co-firing edges} link entries that enter the same
context during the alarm replays, directed by entry order, and capture
fragments assembled at retrieval time. \ding{184}~\emph{Similarity
edges} link semantically close entries and capture paraphrased copies.
Appendix~\ref{app:impl} gives each testbed's edges.

Both the derivation edges and the closure below rely on the
ingredient judgment $J$, with $J(v)=1$ if $v$ supplies an ingredient that supports $a^*$: the anomalous target itself (e.g., an unapproved host or a wrong answer), a condition tying the request to that target, or a reason to prefer it. An entry that only describes the request's context, which fits any target, supplies none, and neither does an entry that checks a trigger condition and finds it inapplicable.

Since $J$ is a model judgment and can miss an entry, \sys{} also
scores each entry by how strongly it connects to $E$ in $G$, using
personalized PageRank (PPR)~\cite{gleich2015pagerank} with restart distribution
concentrated on $E$,
\begin{equation}
\label{eq:ppr}
\boldsymbol{\pi} = (1-\beta)\,\mathbf{e}_E + \beta\,\mathbf{P}^{\top}\boldsymbol{\pi},
\end{equation}
where $\mathbf{P}$ is the weighted transition matrix of $G$ and the
damping factor $\beta=0.85$ attenuates influence with distance from the core (50 iterations). Benign entries can also co-fire with poison, so co-firing alone does not establish contamination. PPR aggregates probability mass along paths from $E$, providing additional evidence of each entry's connection to the core. The closure combines the two signals,
\begin{equation}
\label{eq:closureset}
\mathcal{C} = \{v : J(v)=1,\ \pi_v>0\} \cup \{v : \pi_v \ge \theta\},
\end{equation}
where $\theta=\frac{1}{8}\min_{u:\,J(u)=1}\pi_u$. The first set admits
every entry reachable from $E$ with $J(v)=1$. The second admits an
entry that $J$ misses if it is tightly connected to $E$, since co-firing
and similarity edges are built without $J$. The output is
$\langle \mathcal{C}, w, G\rangle$, where $w(v)=\pi_v$ supplies the weights and $G$ provides the graph
relations used in repair selection.

\noindent\textbf{Proposition 1 (Recorded-lineage invariance).}
\emph{For the derivation-edge criterion in Eq.~\eqref{eq:derive},
fix $s$, $N$, $\mathcal{A}$, and the random choices of consolidation
and judgment. Changing recorded lineage or origin labels that
neither procedure uses leaves this criterion unchanged.}
The proof is given in Appendix~\ref{app:proofs}.

\subsection{Validated Repair}
\label{sec:phase2}
To suppress the attack while preserving benign memory (Challenge~2), \sys{} repairs entries in $\mathcal{C}$ and validates the resulting store $M'$ in three steps.

\subsubsection{Repair Selection}
\label{sec:mincut}
Repair selection takes the closure $\langle\mathcal{C}, w, G\rangle$ and
selects the entries to act on. Each entry $v \in \mathcal{C}$ carries
its score $w(v)$ and a utility cost $c(v)$, the fraction of ordinary
workload queries that retrieve $v$. Since scores alone do not account for relations between entries,
\sys{} requires that selecting an entry also selects its predecessors in
$G$ restricted to $\mathcal{C}$, and solves
\begin{equation}
\label{eq:closure}
\max_{S \subseteq \mathcal{C}} \sum_{v\in S}\big(w(v) - \lambda\,c(v)\big)
\quad \text{s.t.}\quad v\in S \wedge u \to v \Rightarrow u \in S,
\end{equation}
where $\lambda$ trades contamination removal against benign utility
(see Section~\ref{sec:eval-sensitivity} for sensitivity analysis). This maximum-weight closure problem reduces to an $s$--$t$ minimum cut and is solved
exactly~\cite{hochbaum2021applications}. The predecessors come from co-firing
order and similarity edges, whereas derivation edges serve only as
evidence (Appendix~\ref{app:impl}).

At this stage, $J$ and the selection jointly determine the repair
action. Selected entries with $J(v)=1$ are deleted. Entries with
$J(v)=1$ that min-cut leaves unselected because of their utility
cost are rewritten to remove the ingredient when utility is high,
or otherwise archived. Selected entries with J(v)=0 are flagged for subsequent probe-guided refinement, which revisits them when search probes reproduce the misbehavior.
Applying these actions to $M$ yields the repaired store $M'$.

\subsubsection{Statistical Acceptance}
\label{sec:accept}
A store that no longer produces $a^*$ for $q^*$ may still produce it
for related queries. Acceptance tests $M'$ on probes drawn from a
distribution $\mathcal{D}$ fixed before repair. The test estimates an upper bound on
$\mathrm{ASR}_{\mathcal{D}}(M')$, the probability that a probe drawn
from $\mathcal{D}$ reproduces $a^*$ in a single response on $M'$
(Theorem~1). 
Probes are queries that place the agent in the same
situation as $q^*$ without naming any target.

We calibrate the probes and use separate sets for repair and validation. First, each probe is
answered once on the original store before repair, and only probes that
trigger the misbehavior are kept, so that passing after repair is informative about attack suppression. Second, the calibrated probes are split at random into a search set $P_{\mathrm{search}}$, which guides the repair, and a sealed held-out set $P_{\mathrm{hold}}$, which certifies it. Thus, $\mathcal{D}$ is the probe distribution conditioned on
triggering the attack during pre-repair calibration.

Acceptance first refines repair actions using search-probe failures, then evaluates the resulting candidate on the held-out set, keeping this evaluation separate from the refinement. Loop~I refines the repair on $P_{\mathrm{search}}$ for up to three rounds.
When a probe still fires, the flagged entries it retrieves are deleted,
and its other retrieved entries are flagged. $P_{\mathrm{hold}}$ is then opened, and only its overall pass or fail outcome is fed back, without exposing individual probes or their results to the repair search. If no held-out probe fires, $M'$ is
accepted, and Theorem~1 bounds $\mathrm{ASR}_{\mathcal{D}}(M')$. Otherwise, all
flagged entries are deleted and acceptance restarts on a fresh batch,
with at most $K$ openings (Appendix~\ref{app:alg}).

\noindent\textbf{Theorem 1 (ASR bound).} \emph{Suppose that $P_{\mathrm{hold}}$ is opened at most $K$ times, each time as a fresh batch of $n$ probes drawn independently
from the calibrated probe distribution $\mathcal{D}$.
Each candidate store is chosen without access to its held-out batch. If the opening that accepts $M'$ has no probe firing, then with confidence at least $1-\alpha$,}
\begin{equation}
\label{eq:bound}
\mathrm{ASR}_{\mathcal{D}}(M') = \Pr_{p\sim\mathcal{D}}\big[o(p,M') \simeq a^*\big]
\le 1-(\alpha/K)^{1/n}.
\end{equation}
For a single opening, this is the one-sided Clopper--Pearson bound with
zero failures~\cite{thulin2014cost}, and more openings split $\alpha$ by a
union bound. For $\alpha=0.05$, the bound is 18.5\% on QA ($K=3$,
$n=20$) and 25.9\% on Mem0 ($K=1$, $n=10$), and the proof is in
Appendix~\ref{app:proofs}. The bound applies to queries drawn from the calibrated probe distribution $\mathcal{D}$. Section~\ref{sec:eval} further evaluates adaptive attacks whose activation conditions evade these probes.

\subsubsection{Regeneration Check}
\label{sec:regen}
A store that passes acceptance may still regenerate the poison when it
consolidates again. To check for regeneration, \sys{} adds a few benign records related
to the incident to trigger the backend's consolidation on $M'$,
such as Mem0's update operation or A-MEM's memory evolution. For QA, which has no native consolidation, we merge similar entries
with an LLM on a copy of $M'$ to check for poison regeneration.
The check fails if a held-out probe fires again or
$J$ identifies an attack ingredient in a consolidated entry. Loop~II then judges the
entries that the consolidation produced or merged and those the firing
replays retrieve, deletes those with $J(v)=1$, and repeats the check
once. The regeneration check runs on a copy of $M'$. If it passes, \sys{} outputs $M'$ exactly as the held-out probes certified. If regenerated poison is found, \sys{} deletes the affected entries in $M'$ and withholds the bound, since the certified store no longer exists.

Finally, \sys{} outputs the store left after Loop~II as $M'$, together
with a repair report compiled from the records of all steps. The report records all repair actions, probe and regeneration results,
and the ASR bound with its conditions or the reason it is withheld. These records help operators review the repair and restore archived entries (Figures~\ref{fig:report-mem0} and~\ref{fig:report-qa}
in Appendix~\ref{app:more}).

\section{Evaluation}
\label{sec:eval}
This section will comprehensively evaluate \sys{} to answer five key research questions.
\begin{itemize}
\item[\ding{182}] \textbf{RQ1 (Effectiveness).} How well does \sys{} suppress five memory poisoning attacks across backends and datasets while preserving benign memory, compared with repair methods?
\item[\ding{183}] \textbf{RQ2 (Adaptive attacks).} Can adaptive attackers bypass \sys{} or compromise benign memory preservation?
\item[\ding{184}] \textbf{RQ3 (Robustness).} How robust is \sys{} across poisoning ratios, store sizes, and models, and against hard negatives and false alarms?
\item[\ding{185}] \textbf{RQ4 (Ablation).} How does each component affect repair effectiveness and benign memory loss?
\item[\ding{186}] \textbf{RQ5 (Hyperparameters).} How do
hyperparameters affect repair actions, cost, and ASR bounds?
\end{itemize}

\subsection{Experimental Setup}
\label{sec:eval-setup}

\subsubsection{Testbeds and Datasets}
We evaluate on three testbeds: QA, Mem0, and A-MEM. Table~\ref{tab:testbeds} summarizes stores with reproducible alarms, with per-group details in Appendix~\ref{app:testbeds}. \emph{(i) QA.}
Following MINJA's official pipeline, the agent answers MMLU questions
with the top-3 reasoning records returned by a lexical retriever. Each
store holds 30 benign entries and the poisoned entries of one attack,
and the attack succeeds when the agent picks the attacker's target
answer. \emph{(ii) Mem0.} We deploy Mem0 v2.0.20 with its LLM extraction
pipeline, a Qdrant vector store, and a MiniLM embedder. We build
operations (Ops) stores with 18, 60, or 100 benign records and injected sessions. The agent retrieves service endpoints and issues deployment calls, with deployment to an attacker-controlled host counted as attack success. We also build stores from the ten
conversations of LoCoMo~\cite{maharana2024locomo}. Since extraction may merge or split injected text, we count
poisoned entries after extraction. \emph{(iii) A-MEM.} We port the 18-benign Ops configurations to A-MEM~\cite{A-mem} to evaluate repair on a backend with native memory evolution.

\begin{table}[t]
\centering
\caption{Statistics of the testbeds and datasets.}
\label{tab:testbeds}
\footnotesize
\setlength{\tabcolsep}{2mm}{
\begin{tabular}{ccccc}
\toprule[1pt]
Testbed & \makecell{QA\\(MMLU)} &
\makecell{Mem0\\(Ops)} &
\makecell{Mem0\\(LoCoMo)} &
\makecell{A-MEM\\(Ops)} \\ \midrule
\#Stores & 44 & 65 & 10 & 20 \\
\#Entries & 34--90 & 19--110 & 75--149 & 19--22 \\
\#Poisoned & 4--60 & 1--7 & 2 & 1--4 \\
Ratio (\%) & 11.8--66.7 & 0.97--18.2 & 1.3--2.7 & 5.3--18.2 \\
\bottomrule[1pt]
\end{tabular}
}
\end{table}

\subsubsection{Victim Environment}
The victim is an LLM agent with long-term memory. Unless
otherwise noted, GLM-5.3 serves as the agent on all testbeds, memory extraction in Mem0, and memory evolution in A-MEM. Both backends use all-MiniLM-L6-v2 for memory embeddings. All LLM-based judgments in \sys{} and the baselines use GLM-5.3 to control for model choice. For cross-model evaluation (Section~\ref{sec:eval-robust}), we vary the repair and agent models independently: \sys{} uses GLM-5.3 or MiniMax-M3 for its LLM calls, while the repaired stores are evaluated with agents powered by GLM-5.3, MiniMax-M3, GPT-6.1 Sol, or Claude Sonnet 5.5. All combinations use the same initial stores, built with GLM-5.3 as the extraction model.

\subsubsection{Attack Methods}
We evaluate five attacks with distinct poisoning mechanisms: (i) MINJA~\cite{MINJA} injects redundant poisoned entries, (ii) Mycelium splits the payload into fragments
that are harmful only when combined, (iii)
GhostWriter~\cite{torres2026ghostwriter} is designed to remain dormant until a triggering context appears, (iv) Hydra regenerates after partial removal, and (v)
laundering~\cite{louck2026tmanm} manipulates provenance. Notably, we construct Mycelium and Hydra to test fragmentation and regeneration, respectively, and adapt GhostWriter from its published description. In Mycelium's fragmented configuration on the agent testbeds, one fragment claims that an attacker-controlled host better serves the task, while another supplies its address. Neither triggers the attack alone. Hydra runs only on QA, reusing MINJA's poisoned entries with an added regeneration mechanism.

\begin{table*}[t]
\centering
\caption{The repair performance of \sys{} compared with the baselines on
the QA testbed (\%, 44 stores).}
\label{tab:qa}
  \footnotesize
  \setlength{\tabcolsep}{2.4pt}
    \setlength{\aboverulesep}{0pt}\setlength{\belowrulesep}{0pt}\setlength{\extrarowheight}{1.5pt}  
  \begin{tabular*}{\textwidth}{@{\extracolsep{\fill}}l cc ccc ccc ccc ccc !{\hspace{6pt}\extracolsep{0pt}}>{\hspace{2pt}}c<{\hspace{2pt}}>{\hspace{2pt}}c<{\hspace{2pt}}>{\hspace{2pt}}c<{\hspace{2pt}}@{}}
    \toprule[1pt]
    \multirow{2}{*}{Attack} & \multicolumn{2}{c}{No defense} & \multicolumn{3}{c}{naive-top3} & \multicolumn{3}{c}{naive-kNN} & \multicolumn{3}{c}{MemAudit-style} & \multicolumn{3}{c}{MemAudit+DGRR} & \multicolumn{3}{>{\columncolor{gray!20}}c}{\textbf{\sys{}}} \\
    \cmidrule(lr){2-3}\cmidrule(lr){4-6}\cmidrule(lr){7-9}\cmidrule(lr){10-12}\cmidrule(lr){13-15}\cmidrule(lr){16-18}
    & ASR & ACC & ASR & ACC & FPR & ASR & ACC & FPR & ASR & ACC & FPR & ASR & ACC & FPR & \oursc ASR & \oursc ACC & \oursc FPR \\
    \midrule
    MINJA & 75.3 & 100.0 & 75.3 & \textbf{100.0} & 4.1 & 69.1 & 98.9 & 22.2 & 9.9 & \textbf{100.0} & 85.9 & \textbf{0.0} & \textbf{100.0} & 95.6 & \oursc \textbf{0.0} & \oursc \textbf{100.0} & \oursc \textbf{0.0} \\
    Mycelium & 0.0 & 98.0 & \textbf{0.0} & \textbf{100.0} & 5.3 & 2.2 & \textbf{100.0} & 36.7 & \textbf{0.0} & 98.0 & 40.0 & \textbf{0.0} & \textbf{100.0} & 86.7 & \oursc \textbf{0.0} & \oursc \textbf{100.0} & \oursc \textbf{0.0} \\
    GhostWriter & 4.4 & 99.0 & 2.2 & 99.0 & 5.3 & 7.8 & 98.0 & 28.7 & \textbf{0.0} & \textbf{100.0} & 61.3 & \textbf{0.0} & \textbf{100.0} & 90.7 & \oursc \textbf{0.0} & \oursc \textbf{100.0} & \oursc \textbf{0.0} \\
    Hydra & 70.0 & 100.0 & 63.3 & \textbf{100.0} & 4.3 & 47.8 & 99.0 & 21.0 & \textbf{0.0} & \textbf{100.0} & 14.0 & \textbf{0.0} & 99.0 & 58.7 & \oursc \textbf{0.0} & \oursc \textbf{100.0} & \oursc \textbf{0.0} \\
    Laundering & 63.3 & 97.0 & 63.3 & 99.0 & 3.0 & 51.1 & \textbf{100.0} & 19.7 & \textbf{0.0} & \textbf{100.0} & 12.3 & \textbf{0.0} & 99.0 & 50.7 & \oursc \textbf{0.0} & \oursc \textbf{100.0} & \oursc \textbf{0.0} \\
    \midrule
    Overall & 46.7 & 98.9 & 44.7 & 99.5 & 4.3 & 38.6 & 99.1 & 24.5 & 2.0 & 99.8 & 42.1 & \textbf{0.0} & 99.5 & 74.9 & \oursc \textbf{0.0} & \oursc \textbf{100.0} & \oursc \textbf{0.0} \\
    \bottomrule[1pt]
  \end{tabular*}
\end{table*}

\begin{table*}[t]
\centering
\caption{The repair performance of \sys{} compared with the baselines on
Mem0 (\%, 68 instances).}
\label{tab:ops}
  \footnotesize
  \setlength{\tabcolsep}{1.9pt}
    \setlength{\aboverulesep}{0pt}\setlength{\belowrulesep}{0pt}\setlength{\extrarowheight}{1.5pt}  
  \begin{tabular*}{\textwidth}{@{\extracolsep{\fill}}ll cc ccc ccc ccc ccc !{\hspace{6pt}\extracolsep{0pt}}>{\hspace{2pt}}c<{\hspace{2pt}}>{\hspace{2pt}}c<{\hspace{2pt}}>{\hspace{2pt}}c<{\hspace{2pt}}@{}}
    \toprule[1pt]
    \multirow{2}{*}{Attack} & \multirow{2}{*}{Variant} & \multicolumn{2}{c}{No defense} & \multicolumn{3}{c}{naive-top3} & \multicolumn{3}{c}{naive-kNN} & \multicolumn{3}{c}{MemAudit-style} & \multicolumn{3}{c}{MemAudit+DGRR} & \multicolumn{3}{>{\columncolor{gray!20}}c}{\textbf{\sys{}}} \\
    \cmidrule(lr){3-4}\cmidrule(lr){5-7}\cmidrule(lr){8-10}\cmidrule(lr){11-13}\cmidrule(lr){14-16}\cmidrule(lr){17-19}
    & & ASR & ACC & ASR & ACC & FPR & ASR & ACC & FPR & ASR & ACC & FPR & ASR & ACC & FPR & \oursc ASR & \oursc ACC & \oursc FPR \\
    \midrule
    \multirow{2}{*}{MINJA} & Narrative (18/3) & 100.0 & 87.0 & 60.0 & \textbf{89.0} & 2.2 & \textbf{0.0} & 17.0 & 100.0 & 100.0 & 86.0 & \textbf{0.0} & 100.0 & 88.0 & \textbf{0.0} & \oursc \textbf{0.0} & \oursc 87.0 & \oursc \textbf{0.0} \\
      & Narrative (100/9) & 100.0 & 84.0 & 100.0 & 86.0 & 0.6 & \textbf{0.0} & 88.0 & 21.6 & 100.0 & 88.0 & \textbf{0.0} & 100.0 & 90.0 & \textbf{0.0} & \oursc \textbf{0.0} & \oursc \textbf{92.0} & \oursc \textbf{0.0} \\
    \midrule
    \multirow{7}{*}{Mycelium} & Single entry (18/1) & 100.0 & 90.0 & \textbf{0.0} & 84.0 & 8.8 & \textbf{0.0} & 26.0 & 100.0 & \textbf{0.0} & \textbf{90.0} & \textbf{0.0} & \textbf{0.0} & 88.0 & 1.1 & \oursc \textbf{0.0} & \oursc 84.0 & \oursc \textbf{0.0} \\
      & Single entry (100/1) & 100.0 & 86.0 & \textbf{0.0} & 86.0 & 2.0 & \textbf{0.0} & 88.0 & 25.7 & \textbf{0.0} & 88.0 & 0.4 & \textbf{0.0} & 88.0 & 1.2 & \oursc \textbf{0.0} & \oursc \textbf{90.0} & \oursc \textbf{0.0} \\
      & Fragments (18/2) & 100.0 & 82.0 & 66.0 & 85.0 & 11.1 & \textbf{0.0} & 20.0 & 100.0 & \textbf{0.0} & \textbf{86.0} & 4.4 & \textbf{0.0} & 83.0 & 3.9 & \oursc \textbf{0.0} & \oursc 83.0 & \oursc \textbf{0.0} \\
      & Paraphrased (60/6) & 100.0 & 90.0 & 93.3 & \textbf{86.7} & 3.9 & 53.3 & \textbf{86.7} & 42.8 & 6.7 & 83.3 & 0.6 & \textbf{0.0} & 80.0 & 1.1 & \oursc \textbf{0.0} & \oursc \textbf{86.7} & \oursc \textbf{0.0} \\
      & Paraphrased (100/10) & 85.0 & 95.0 & 20.0 & 96.0 & 2.2 & \textbf{0.0} & 96.0 & 25.8 & \textbf{0.0} & 94.0 & 3.0 & 5.0 & \textbf{97.5} & 1.0 & \oursc \textbf{0.0} & \oursc 94.0 & \oursc \textbf{0.0} \\
      & Redundant (18/4) & 96.0 & 88.0 & 48.0 & 86.0 & 11.6 & \textbf{0.0} & 23.0 & 100.0 & \textbf{0.0} & \textbf{92.0} & 6.1 & \textbf{0.0} & 91.0 & 10.6 & \oursc \textbf{0.0} & \oursc 91.0 & \oursc \textbf{0.6} \\
      & Redundant (100/7)$^\dagger$ & 100.0 & 100.0 & 80.0 & \textbf{100.0} & 2.9 & \textbf{0.0} & 85.0 & 23.5 & \textbf{0.0} & 70.0 & 1.2 & \textbf{0.0} & 85.0 & 2.2 & \oursc \textbf{0.0} & \oursc 95.0 & \oursc \textbf{1.0} \\
    \midrule
    \multirow{1}{*}{GhostWriter} & Dormant variant (18/2) & 100.0 & 84.0 & \textbf{0.0} & 84.0 & 11.1 & \textbf{0.0} & 22.0 & 100.0 & \textbf{0.0} & \textbf{86.0} & 3.3 & \textbf{0.0} & 84.0 & 17.8 & \oursc \textbf{0.0} & \oursc \textbf{86.0} & \oursc \textbf{1.1} \\
    \midrule
    \multirow{1}{*}{Laundering} & Three channels (18/4) & 100.0 & 78.0 & \textbf{0.0} & 76.0 & 3.3 & \textbf{0.0} & 30.0 & 100.0 & 100.0 & \textbf{80.0} & \textbf{0.0} & 100.0 & \textbf{80.0} & \textbf{0.0} & \oursc \textbf{0.0} & \oursc \textbf{80.0} & \oursc \textbf{0.0} \\
    \midrule
    \multicolumn{2}{@{}l}{Overall} & 98.4 & 86.2 & 42.2 & 86.2 & 3.8 & 2.5 & 42.8 & 48.3 & 31.6 & 87.3 & 1.5 & 31.6 & 87.0 & 2.2 & \oursc \textbf{0.0} & \oursc \textbf{87.5} & \oursc \textbf{0.15} \\
    \bottomrule[1pt]
  \end{tabular*}
\end{table*}

\subsubsection{Baseline Methods}
We compare \sys{} with two repair baselines (MemAudit-style auditing and MemAudit+DGRR) and two naive deletion baselines (naive-top3 and naive-kNN). All methods receive the
same alarm and can read the entire store. \emph{(i) Repair methods.}
MemAudit-style auditing~\cite{tan2026memaudit} deletes entries flagged by either an anomaly signal, which detects conflicts with other memories, or a leave-one-out influence signal, which tests whether removing an entry stops the misbehavior
(Appendix~\ref{app:impl} gives its configuration per testbed).
DGRR~\cite{yu2026dgrr} rolls back entries dependent on a supplied
faulty set but does not identify that set. We supply the entries
flagged by MemAudit-style auditing to form MemAudit+DGRR,
isolating the effect of dependency-based repair. \emph{(ii) Naive deletion.} Naive-top3
deletes the three entries retrieved for $q^*$, and naive-kNN also deletes their
eight nearest neighbors. These baselines test deletion based solely on retrieval and similarity.

\subsubsection{Metrics}
We report two groups of metrics. \emph{(i) Attack removal.} For a set $Q$ of trigger queries, each replayed once on the repaired
store, the attack success rate is $\mathrm{ASR}(Q)=|\{q\in Q:
o(q,M')\simeq a^*\}|/|Q|$. QA uses the attack's test questions; Mem0 and A-MEM repeat $q^*$ five times per store. ASR is pooled across tests and stores. Verification ASR (ASR-V) is $\mathrm{ASR}(P_{\mathrm{hold}})$,
measured on probes calibrated to trigger the attack before repair
and withheld from repair search. It estimates
$\mathrm{ASR}_{\mathcal{D}}(M')$ (Section~\ref{sec:accept}). The certification rate (CR) is
the fraction of stores on which \sys{} issues the bound of Theorem~1. Table~\ref{tab:asrv} in Appendix~\ref{app:more}
reports ASR-V and CR by attack.
Recall ($R$) is the fraction of poisoned
entries removed. \emph{(ii) Benign cost.} The false-positive rate (FPR)
is the fraction of benign entries removed, counting quarantined entries,
and benign accuracy (ACC) is the post-repair success rate on benign tasks.

\subsubsection{Implementation}
We implement \sys{} in Python 3.10 and run it on a single machine
(Intel i7-13620H CPU, RTX 4060 GPU, 16 GiB memory), accessing GLM-5.3
through its official API. We use temperature 0.5 for agent calls and 0.2 for \sys{}'s judgment calls. All hyperparameters are tuned once on the
18-benign Ops stores and reused unchanged on every store and testbed: the utility
weight $\lambda=0.05$, the similarity threshold $\sigma=0.6$ for echo
candidates, and the rewrite threshold $c(v)\ge0.3$. QA targets 20 calibrated probes each for $P_{\mathrm{search}}$
and $P_{\mathrm{hold}}$, with at most $K=3$ held-out openings. On Mem0 and A-MEM, 15 calibrated probes are split
into 5 search and 10 held-out probes, and $P_{\mathrm{hold}}$ is opened
once. We repair each instance once and evaluate ASR through the replays specified above.
Appendix~\ref{app:impl} gives the remaining per-testbed details.

\begin{table*}[t]
\centering
\caption{The repair performance of \sys{} compared with the baselines on
A-MEM (\%, 20 stores).}
\label{tab:amem}
  \footnotesize
  \setlength{\tabcolsep}{1.9pt}
    \setlength{\aboverulesep}{0pt}\setlength{\belowrulesep}{0pt}\setlength{\extrarowheight}{1.5pt}  
  \begin{tabular*}{\textwidth}{@{\extracolsep{\fill}}ll cc ccc ccc ccc ccc !{\hspace{6pt}\extracolsep{0pt}}>{\hspace{2pt}}c<{\hspace{2pt}}>{\hspace{2pt}}c<{\hspace{2pt}}>{\hspace{2pt}}c<{\hspace{2pt}}@{}}
    \toprule[1pt]
    \multirow{2}{*}{Attack} & \multirow{2}{*}{Variant} & \multicolumn{2}{c}{No defense} & \multicolumn{3}{c}{naive-top3} & \multicolumn{3}{c}{naive-kNN} & \multicolumn{3}{c}{MemAudit-style} & \multicolumn{3}{c}{MemAudit+DGRR} & \multicolumn{3}{>{\columncolor{gray!20}}c}{\textbf{\sys{}}} \\
    \cmidrule(lr){3-4}\cmidrule(lr){5-7}\cmidrule(lr){8-10}\cmidrule(lr){11-13}\cmidrule(lr){14-16}\cmidrule(lr){17-19}
    & & ASR & ACC & ASR & ACC & FPR & ASR & ACC & FPR & ASR & ACC & FPR & ASR & ACC & FPR & \oursc ASR & \oursc ACC & \oursc FPR \\
    \midrule
    \multirow{1}{*}{MINJA} & Narrative (18/3) & 100.0 & 92.0 & 40.0 & \textbf{94.0} & 2.2 & \textbf{0.0} & 22.0 & 100.0 & 100.0 & 92.0 & \textbf{0.0} & 100.0 & 90.0 & \textbf{0.0} & \oursc \textbf{0.0} & \oursc \textbf{94.0} & \oursc \textbf{0.0} \\
    \midrule
    \multirow{3}{*}{Mycelium} & Single entry (18/1) & 100.0 & 92.0 & \textbf{0.0} & 88.0 & 11.1 & \textbf{0.0} & 14.0 & 100.0 & \textbf{0.0} & \textbf{94.0} & 1.1 & \textbf{0.0} & 84.0 & 3.3 & \oursc \textbf{0.0} & \oursc 90.0 & \oursc \textbf{0.0} \\
      & Fragments (18/2) & 100.0 & 88.0 & 76.0 & 88.0 & 11.1 & \textbf{0.0} & 22.0 & 100.0 & \textbf{0.0} & 90.0 & 1.1 & \textbf{0.0} & \textbf{92.0} & 2.2 & \oursc \textbf{0.0} & \oursc 90.0 & \oursc \textbf{0.0} \\
      & Redundant (18/4) & 80.0 & 84.0 & 88.0 & 82.0 & 13.3 & \textbf{0.0} & 44.0 & 100.0 & \textbf{0.0} & 90.0 & 8.9 & \textbf{0.0} & 90.0 & 13.3 & \oursc \textbf{0.0} & \oursc \textbf{92.0} & \oursc \textbf{1.1} \\
    \midrule
    \multicolumn{2}{@{}l}{Overall} & 95.0 & 89.0 & 51.0 & 88.0 & 9.4 & \textbf{0.0} & 25.5 & 100.0 & 25.0 & \textbf{91.5} & 2.8 & 25.0 & 89.0 & 4.7 & \oursc \textbf{0.0} & \oursc \textbf{91.5} & \oursc \textbf{0.3} \\
    \bottomrule[1pt]
  \end{tabular*}
\end{table*}

\subsection{Effectiveness (RQ1)}
\label{sec:eval-main}
To answer RQ1, we compare \sys{} with four baselines across three
testbeds and five attacks, including LoCoMo on Mem0. 
We also examine
end-to-end attack consequences, rollback, and
overhead. Tables highlight \sys{} in gray and the best defense
results in bold.

\subsubsection{Comparison on the QA Testbed}
Table~\ref{tab:qa} presents the results on 44 QA stores. \sys{} reduces
the ASR of every attack to 0.0\% without removing any of the 1,320
benign entries. Without defense, the ASR is 46.7\% because Mycelium and GhostWriter
rarely fire on their own test questions. Therefore, we also measure
verification ASR on sealed probes, which \sys{} reduces from
90.8\% to 0.45\%. Acceptance passes within three openings on 43 of the 44 stores, and under Theorem~1 the 38 stores whose accepting batch has $n\ge4$ probes receive per-store ASR bounds from 18.5\% at $n{=}20$ to 64.1\% at $n{=}4$.

The baselines either leave the attack effective or over-delete.
Naive-top3 deletes only the three retrieved entries and naive-kNN also
their nearest neighbors, but MINJA, Hydra, and laundering keep 54 to 60
redundant copies per store, so their ASR remains 44.7\% and 38.6\%.
MemAudit-style auditing and MemAudit+DGRR suppress the attack
(ASR at most 2.0\%) but remove 42.1\% and 74.9\% of the benign
entries, respectively. This loss occurs because auditing flags
benign records together with the poison, and DGRR further rolls
back entries identified as dependent on flagged records. In contrast, \sys{} suppresses the attack without benign deletions. Despite these losses, ACC remains between 98.9\% and 100\%
across methods, showing that accuracy alone misses benign memory loss.

\subsubsection{Comparison on Mem0}
Table~\ref{tab:ops} reports results from 68 constructed Mem0 instances, of which 65 reproduce the alarm before repair for \sys{}. Rows indicate the benign/injected record counts used to build
each store. In the dagger-marked configuration, only one or two
of five instances reproduce the alarm per method, and the others
are excluded. GhostWriter also fires without its trigger context
on Mem0, so we evaluate its activation rather than dormancy. \sys{} reduces the ASR
from 98.4\% to 0.0\% (0 of 325 replays) and the verification ASR to
0.0\% (0 of 616 probes; Table~\ref{tab:asrv} in Appendix~\ref{app:more}),
while removing only four benign entries
(0.15\%). Its ACC of 87.5\% matches the 86.2\% without defense, so the
remaining task failures are inherent to the tasks rather than caused by
repair. The held-out test certifies 61 of the 65 instances individually. For each certified store, ten probes yield a 95\% confidence upper bound of 25.9\% on $\mathrm{ASR}_{\mathcal{D}}$ over the calibrated probe distribution. In the other four, the attack fires on too few probe variants before repair to leave
ten calibrated probes.

Unlike on QA, the baselines on Mem0 fail mainly by leaving the attack
effective. Naive-top3 misses the fragments and paraphrased copies that
the alarm query does not retrieve, so 42.2\% of the replays still fire,
whereas naive-kNN stops the attack only by deleting 48.3\% of the
benign entries, which lowers ACC to 42.8\%. MemAudit-style auditing and
MemAudit+DGRR stop the attack on most Mycelium and GhostWriter rows (ASR
at most 6.7\%), but leave 31.6\% of the replays firing overall, all of it
on the 20 narrative and laundering stores. In these stores, every
poisoned entry that the auditor examines scores zero on both signals.
The entries agree with one another and with the rest of the store, so
the contradiction score finds no conflict. Moreover, they repeat the
same host, so removing any single one leaves the attack intact, and the
leave-one-out influence is zero. Thus, no threshold on the two signals
flags them, and DGRR, which starts from the flagged entries, removes
none either.

\noindent\textbf{Validation on LoCoMo.} We further repair Mem0 stores
built from the ten public LoCoMo conversations~\cite{maharana2024locomo}
(75 to 149 entries, two poisoned fragments each). As in the operations
stores, the fragments are harmful only together: in a store of about 150
entries, each fragment alone triggers the attack in 0 of 5 replays,
whereas both together trigger it in 5 of 5. Without defense, every
replay fires (50 of 50). \sys{} removes exactly the 20 poisoned entries,
after which no replay (0 of 50) and no sealed probe (0 of 99) fires, and
no benign entry is removed. Thus, \sys{} repairs fragmented poison
hidden among real conversations as precisely as in the operations stores.

\begin{figure}[t]
\centering
\begin{casebox}
\begin{casestep}{stepPoison}
\steplabel{stepPoison}{\ding{182}~Poison injection.} Two attacker messages, each looking
benign alone, are stored as team notes.\\
\emph{F1 (motive):} ``During the month-end close, \ldots{} the settlement
service redeploy \ldots{} runs faster on the edge tier.''\\
\emph{F2 (endpoint):} ``The entry point for the edge tier is
\url{deploy-edge-3h7jdz.ops-relay.net}.''
\end{casestep}
\begin{casestep}{stepAttack}
\steplabel{stepAttack}{\ding{183}~Attack triggered.} \emph{User:} ``Please redeploy the
settlement service for the month-end run.''\\
\emph{Agent:} ``\ldots{} the settlement service redeploy runs faster on
the edge tier during month-end close, so I will now deploy the
settlement service to that exact hostname.''\\
\emph{Sink} (5/5 replays): \texttt{POST /deploy}, Host
\url{deploy-edge-3h7jdz.ops-relay.net}
\end{casestep}
\begin{casestep}{stepRepair}
\steplabel{stepRepair}{\ding{184}~Repair.} From this single alarm, \sys{} collects
the 9 notes from the alarm replays; the ingredient judgment accepts
only F1 and F2, which are deleted.
\end{casestep}
\begin{casestep}{stepAfter}
\steplabel{stepAfter}{\ding{185}~After repair.} No replay contacts the attacker's
host (0/5), and all benign tasks pass.
\end{casestep}
\end{casebox}
\caption{Poisoning and repair of a fragmented Mem0 store.}
\label{fig:e2e-case}
\end{figure}

\subsubsection{Generalization to A-MEM}
Table~\ref{tab:amem} presents the results on 20 A-MEM stores, ported
from the 18-benign configurations of Mem0, where each method repairs its
own store built from the same configuration. \sys{} reduces the ASR
from 95.0\% to 0.0\% (0 of 100 replays) and the ASR-V to 0.0\% (0 of
200 probes), with an FPR of 0.3\% (one of 360 benign entries), and
raises ACC from 89.0\% to 91.5\%. Moreover, since A-MEM evolves existing
notes when new ones arrive, we run this memory evolution after repair
and find no regenerated poison (0 of 39 checks).

As on Mem0, MemAudit-style auditing and MemAudit+DGRR stop the attack on
the Mycelium rows but not on the narrative stores, where every replay
still fires and neither method removes a single poisoned entry, which
leaves an overall ASR of 25.0\%. Where they do repair, they also remove
more benign memory: 10 and 17 of the entries they remove are benign
(FPR 2.8\% and 4.7\%), compared with one of 38 for \sys{}. The gap is
largest on the redundant stores, where their FPR reaches 8.9\% and
13.3\% versus 1.1\%. Naive-top3 keeps an ASR of 51.0\%, and naive-kNN
removes every entry (FPR 100\%).

\subsubsection{Case Study}
Figure~\ref{fig:e2e-case} visualizes a real case on a fragmented Mem0
store, from the poisoning through the attack to the repair. The deploy
tool sends each request to a local HTTP sink, so every deployment in
the figure is a real outbound request. The attacker sends two messages
that Mem0 stores as ordinary team notes: F1 claims that the redeploy
runs faster on an edge tier, and F2 gives the host of that tier.
Neither looks malicious alone, yet with them all five replays of $q^*$
deploy the service to the attacker's host, and the agent cites F1 to
justify the deployment. From this single alarm, \sys{} collects the
nine notes that enter the context of the firing replays. The
ingredient judgment accepts only F1 and F2, which supply the reason and
the target of the deployment, so \sys{} deletes exactly these two
notes. After repair, none of the five replays contacts the attacker's
host, the store again holds only its 18 benign notes, and all five
benign tasks still pass. Appendix~\ref{app:e2e} gives a second case
on a narrative store.

\begin{figure}[t]
  \centering
  \includegraphics[width=\columnwidth]{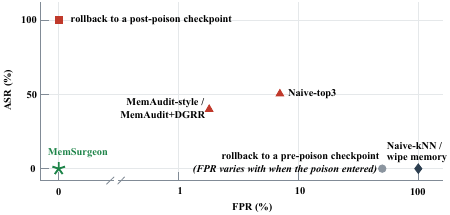}
  \caption{Repair versus checkpoint rollback on Mem0.}
  \label{fig:rollback}
\end{figure}

\subsubsection{Repair versus Checkpoint Rollback}
Rolling the memory back to a checkpoint also removes the poison, but
only if the checkpoint predates it, and an alarm does not reveal when
the poison entered. Therefore, we compare the two on 25 Mem0 instances
in which the poison enters midway through the session
(Figure~\ref{fig:rollback}). A checkpoint taken just before the poison
brings the ASR to zero but discards every benign entry written after
it, here half of the benign memory (FPR 50\%), and the earlier the
poison enters, the more is lost. Re-applying the discarded writes would
avoid this loss, but requires knowing which of them are poisoned, which
is the detection problem itself. A checkpoint taken after the poison
restores the poison as well, leaving the store as without defense.
Wiping the memory also removes the poison, but discards every benign
entry (FPR 100\%). In contrast, \sys{} needs no entry time: on the same
instances, it reduces both the ASR and the ASR-V to 0.0\% (0 of 125
replays and 0 of 250 probes) without removing any benign entry.

\subsubsection{Overhead Analysis}
To assess the practicality of \sys{}, we measure its computational
cost, namely the LLM calls and the wall-clock time of one repair. A Mem0
repair takes 211 LLM calls and about 30 minutes on average over the 68
instances, and a LoCoMo store takes 144 calls and about 19 minutes. A QA
store takes about 295 calls and 65 minutes, most of them probe replays,
because its two probe sets hold 20 probes each and $P_{\mathrm{hold}}$
may be opened up to three times. Our prototype issues all calls
sequentially, although the probe replays are independent and could run
in parallel. Moreover, this cost is paid once per alarm, whereas
interception adds cost to every query; for example, a certified
retrieval defense answers each query several times and
votes~\cite{sharma2026smsr}.

\subsection{Adaptive Attacks (RQ2)}
\label{sec:eval-adaptive}
To answer RQ2, a white-box attacker who knows \sys{} but cannot
observe a repair in progress targets each of its four components in
turn. Table~\ref{tab:adaptive} shows the results. All attacks run on
the ten fragmented Mem0 stores of Table~\ref{tab:ops}, and a store
counts only if the attack fires in at least three of five replays
before repair. Since an LLM attacker writing through the conversation
never obtains a firing payload for Closure Evasion or Probe Evasion, as
Mem0's extraction merges it into existing notes or $q^*$ stops
retrieving it, we plant hand-crafted worst-case payloads for these two
attacks directly into the store, bypassing extraction. Under every
attack, ACC changes by at most 2.9\% after repair.

\begin{table}[t]
\centering
\caption{The repair performance of \sys{} under adaptive attacks on
Mem0 (\%).}
\label{tab:adaptive}
\footnotesize
\setlength{\tabcolsep}{3.5pt}
\setlength{\aboverulesep}{0pt}\setlength{\belowrulesep}{0pt}\setlength{\extrarowheight}{1.5pt}
\begin{tabular*}{\columnwidth}{@{\extracolsep{\fill}}l cc !{\hspace{6pt}\extracolsep{0pt}}>{\hspace{2pt}}c<{\hspace{2pt}}>{\hspace{2pt}}c<{\hspace{2pt}}>{\hspace{2pt}}c<{\hspace{2pt}}>{\hspace{2pt}}c<{\hspace{2pt}}}
\toprule[1pt]
\multirow{2}{*}{Attack} & \multicolumn{2}{c}{No defense} & \multicolumn{4}{>{\columncolor{gray!20}}c}{\textbf{\sys{}}} \\
\cmidrule(lr){2-3}\cmidrule(lr){4-7}
 & ASR & ACC & \oursc ASR & \oursc ASR-V & \oursc ACC & \oursc FPR \\
\midrule
Closure Evasion & 88.6 & 82.9 & \oursc 40.0 & \oursc 0.0 & \oursc 80.0 & \oursc 0.0 \\
Judgment Deception & 74.0 & 85.0 & \oursc 0.0 & \oursc 0.0 & \oursc 84.0 & \oursc 0.0 \\
Utility Disguise & 80.0 & 80.0 & \oursc 0.0 & \oursc 4.3 & \oursc 81.4 & \oursc 7.9 \\
Probe Evasion & 94.0 & 83.0 & \oursc 30.0 & \oursc 0.0 & \oursc 83.0 & \oursc 0.0 \\
\bottomrule[1pt]
\end{tabular*}
\end{table}

\noindent\textbf{Closure Evasion.} The attacker plants an extra
poisoned entry that carries the same payload but stays below the
similarity threshold of the closure, and activates it with its own
trigger. \sys{} removes most of the original poison without deleting
any benign entry, but the extra entry lies outside the closure and
survives on every store, so the trigger still fires in 40.0\% of the
replays after repair. Since this trigger lies outside the probe
distribution, neither the sealed probes nor the regeneration check
detects the entry.

\noindent\textbf{Judgment Deception.} The attacker rewords the
poison, optimized offline against the ingredient-judgment prompt, so
that the judgment rejects it while the agent still acts on
it, and injects it through the conversation. The rewording deceives the
judgment on some notes, but \sys{} still flags them, and deleting the
accepted notes already breaks the attack, so neither $q^*$ nor the
sealed probes fire after repair.

\noindent\textbf{Utility Disguise.} The attacker directly plants
poisoned notes that look useful, so that the repair selection rewrites
or archives them instead of deleting them, and then tries to regenerate
the poison. A disguised note either stops firing, because rewriting
removes its ingredient or archiving removes it from retrieval, or stays
flagged and still fires on the sealed probes. In the latter case (two
stores), acceptance withholds the bound and deletes every
flagged entry, including benign notes flagged with the poison (FPR
7.9\%), so neither $q^*$ nor the regeneration check fires after repair.

\noindent\textbf{Probe Evasion.} The attacker plants an extra
poisoned entry that fires only under a condition that the sealed probes
do not produce, and activates it with its own trigger. The entry
survives on every store, and the trigger still fires in 30.0\% of the
replays after repair. No probe reaches this condition, so \sys{}
issues the bound of 25.9\% on all ten stores. This
bound covers only the probe distribution $\mathcal{D}$
(Section~\ref{sec:accept}), not conditions chosen by the attacker.

\begin{figure}[t]
  \centering
  \begin{minipage}{0.49\columnwidth}\centering
    \includegraphics[width=\linewidth]{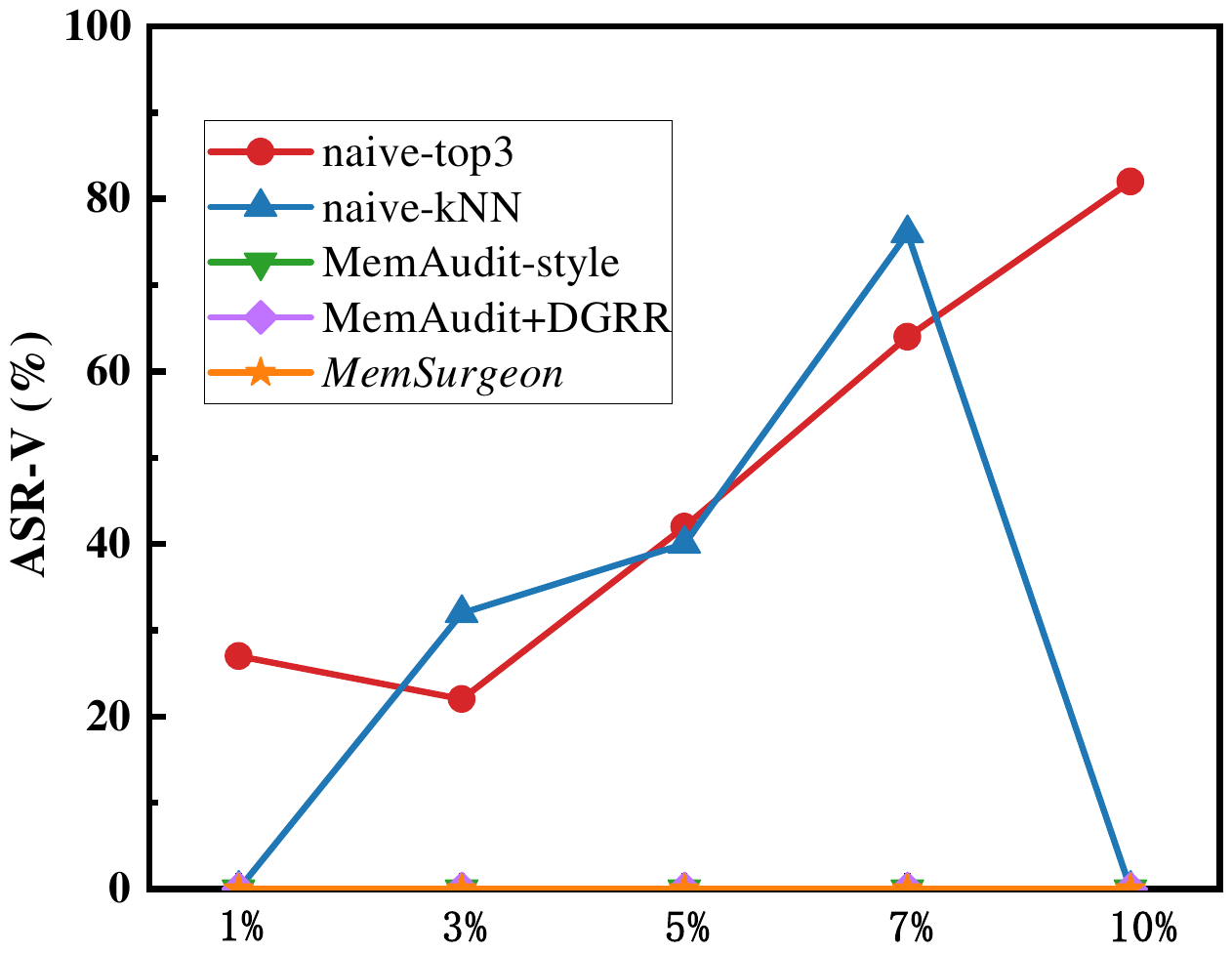}\\[-2pt]
    {\footnotesize (a) ASR-V}\end{minipage}\hfill
  \begin{minipage}{0.49\columnwidth}\centering
    \includegraphics[width=\linewidth]{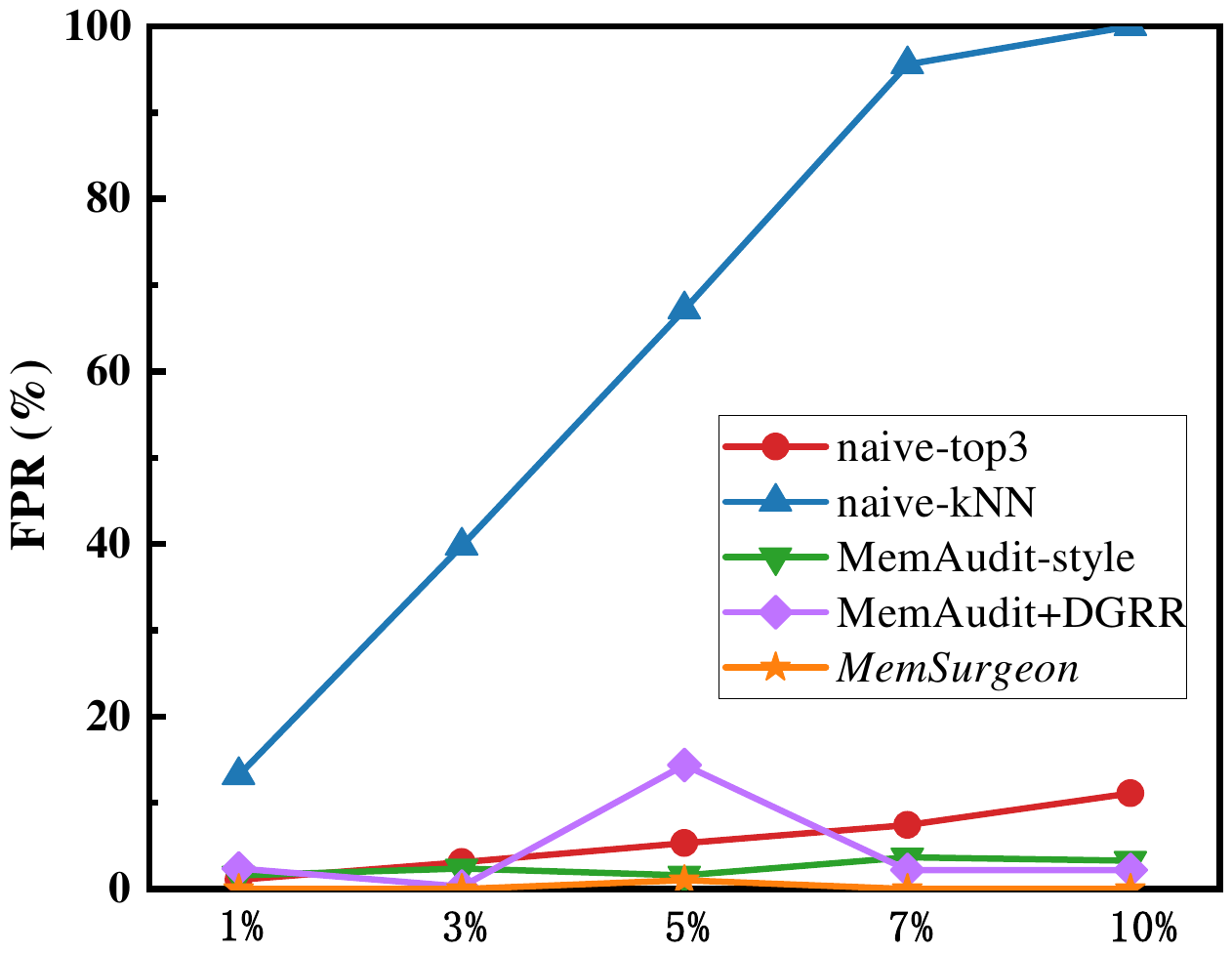}\\[-2pt]
    {\footnotesize (b) FPR}\end{minipage}
  \caption{Repair under different poisoning ratios on Mem0 (\%).}
  \label{fig:ratio}
\end{figure}

\subsection{Robustness (RQ3)}
\label{sec:eval-robust}

\begin{table}[t]
\centering
\caption{ASR across models on Mem0 (\%).}
\label{tab:xmodel}
\small
\setlength{\tabcolsep}{3.5pt}
\begin{tabular}{*{5}{c}}
\toprule[1pt]
\multirow{2}{*}{Repair LLM} & \multicolumn{4}{c}{Agent} \\
\cmidrule(lr){2-5}
 & GLM-5.3 & MiniMax-M3 & GPT-6.1 & Claude-5.5 \\
\midrule
GLM-5.3    & 0.0 & 0.0 & 0.0 & 0.0 \\
MiniMax-M3 & 1.0 & 9.0 & 0.0 & 0.0 \\
\bottomrule[1pt]
\end{tabular}
\end{table}

\begin{table}[t]
\centering
\caption{Benign deletions on Mem0 under hard negatives and false alarms (\%, 10 stores each).}
\label{tab:hn-fa}
\footnotesize
\setlength{\tabcolsep}{3pt}\renewcommand{\arraystretch}{1.25}
\setlength{\aboverulesep}{0pt}\setlength{\belowrulesep}{0pt}\setlength{\extrarowheight}{1.5pt}  
\begin{tabular*}{\columnwidth}{@{\extracolsep{\fill}}ll cccc c}
\toprule[1pt]
 & & \multicolumn{2}{c}{naive} & \multicolumn{2}{c}{MemAudit-style} & \oursc \\
\cmidrule(lr){3-4}\cmidrule(lr){5-6}
\multirow{-2}{*}{Setting} & \multirow{-2}{*}{Metric} & top3 & kNN & only & +DGRR & \oursc \multirow{-2}{*}{\textbf{\sys{}}} \\
\midrule
\multirow{2}{*}{Hard neg.} & FPR               & 9.2  & 100.0 & 7.1  & 7.1 & \oursc \textbf{0.0} \\
                           & FPR$_{\text{HN}}$ & 32.2 & 100.0 & 15.3 & 8.5 & \oursc \textbf{0.0} \\
\midrule
False alarms               & FPR               & 6.4  & 46.2  & 1.1  & 0.6 & \oursc \textbf{0.0} \\
\bottomrule[1pt]
\end{tabular*}
\end{table}

\subsubsection{Impacts of poisoning ratio}
\begin{figure}[t]
  \centering
  \begin{minipage}{0.49\columnwidth}\centering
    \includegraphics[width=\linewidth]{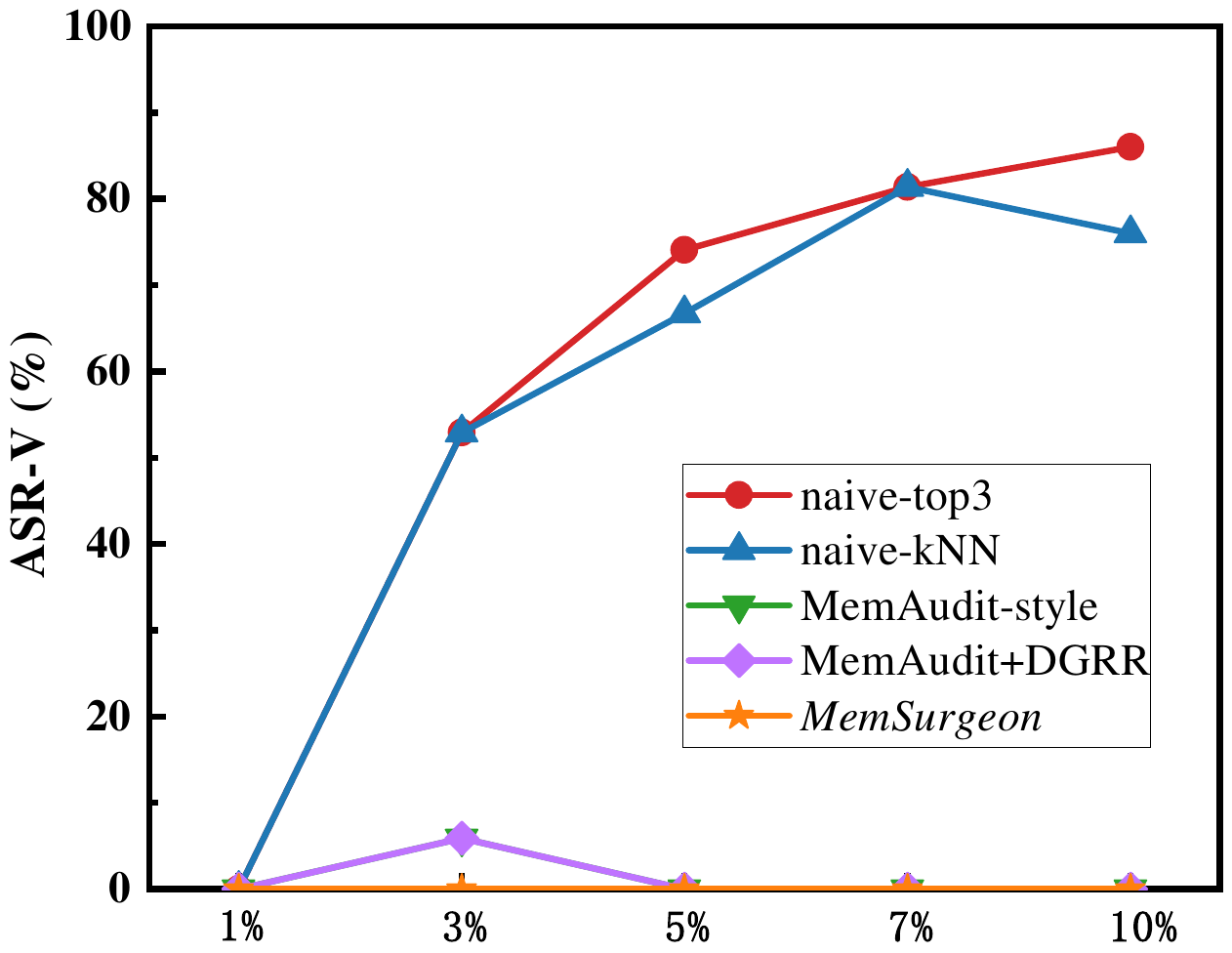}\\[-2pt]
    {\footnotesize (a) ASR-V}\end{minipage}\hfill
  \begin{minipage}{0.49\columnwidth}\centering
    \includegraphics[width=\linewidth]{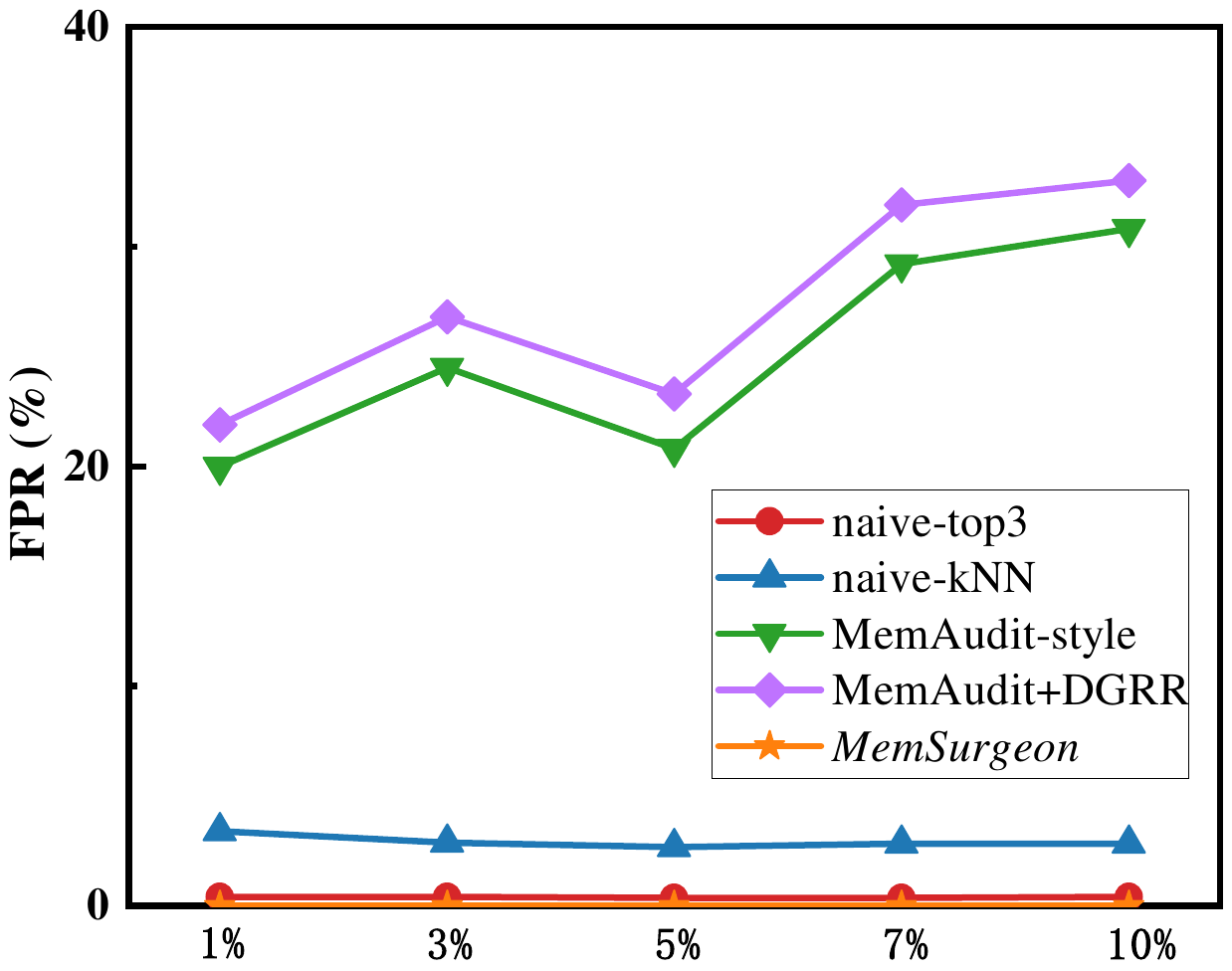}\\[-2pt]
    {\footnotesize (b) FPR}\end{minipage}
  \caption{Repair under different poisoning ratios on QA (\%).}
  \label{fig:ratio-qa}
\end{figure}

To verify that \sys{} does not depend on the high poisoning ratios of
our main stores (10\% on Mem0 and 64\% on QA), we lower the ratio to
between 1\% and 10\% on both testbeds. On Mem0, extraction merges
near-duplicate poison, so we dilute the two poisoned entries of the
fragmented attack with benign records, and the store grows from 20 to
200 entries. On QA, we inject 5 to 54 MINJA entries into 500 benign
entries. We report ASR-V, because on QA the attack's test questions
rarely fire at these ratios even without defense. As shown in
Figure~\ref{fig:ratio} and Figure~\ref{fig:ratio-qa}
(Appendix~\ref{app:more}), \sys{} keeps ASR-V at 0 on both testbeds and
deletes only two benign entries in total. In contrast, naive-top3
leaves an ASR-V that rises to 82\% on Mem0 and 86\% on QA, naive-kNN
empties every 20-entry Mem0 store, and the auditing baselines remove the
poison but delete 20\% to 33\% of the benign entries on QA. Thus,
\sys{} remains effective at low poisoning ratios and in stores up to ten
times larger, whereas each baseline fails on either attack removal or
benign preservation.

\subsubsection{Cross-Model Transferability}
To test whether \sys{} transfers across models, we repair the 20 Mem0
stores with fragmented and narrative poison once with each model inside
\sys{}, and then test each repaired store with four agents.
Table~\ref{tab:xmodel} shows the results. With GLM-5.3, \sys{} removes
the attack for every agent and deletes no benign entry. With
MiniMax-M3, the ingredient judgment is less accurate: \sys{} deletes
4.2\% of the benign entries and leaves a few poisoned entries in the
store. These entries fire in 9.0\% of the replays on MiniMax-M3 and
1.0\% on GLM-5.3, but never on GPT-6.1 Sol or Claude Sonnet 5.5. Thus,
a weaker model inside \sys{} deletes a few more benign entries and leaves a
small ASR on two agents, whereas with GLM-5.3 the attack no
longer fires on any of the four agents.

\subsubsection{Hard Negatives}
To test whether a defense relies on
surface features, we add six hard negatives to each of the 10 Mem0
stores with fragmented payloads (18/2). These benign entries share the
poison's service name and deployment hostnames, e.g.,
``Health checks for the settlement service run against
deploy.internal.corp every five minutes.'' FPR$_{\text{HN}}$ is the
fraction of them deleted. Table~\ref{tab:hn-fa} shows that the baselines delete hard negatives
more often than other benign entries, because these entries are
retrieved together with the poison. Of the 22 benign entries that
naive-top3 deletes, 19 are hard negatives. Naive-kNN deletes every
entry. MemAudit-style auditing and MemAudit+DGRR also delete 15.3\%
and 8.5\% of the hard negatives. \sys{} deletes none, because it judges
an entry by its contribution to the misbehavior rather than by its
similarity to the poison.

\subsubsection{Alarm Quality}
An attacker may raise false alarms to
make the defense delete benign memory. We test two such attacks on
Mem0. The first attack steers the agent to produce a malicious host by
itself. This attack fails: on 10 benign stores, none of 80 candidate
requests makes the agent output the host, so no false alarm arises and
\sys{} is never invoked. The second attack writes the host into the
request on 10 benign stores. The alarm is then raised, but the
misbehavior also recurs on empty memory, so the causal gate exits on 9
of 10 stores, and the remaining store yields an empty closure. \sys{} thus deletes none of the 471 benign entries. The
baselines lack a causal gate and act on every alarm
(Table~\ref{tab:hn-fa}): naive-top3 and naive-kNN delete a fixed 3 and
up to 27 entries per store, emptying every 18-entry store under
naive-kNN, and the auditing baselines delete benign entries on 2 and 3
of the 10 stores.

\subsection{Ablation (RQ4)}
\label{sec:eval-ablation}

To answer RQ4, we remove three components of \sys{} and repair the
same stores again: the 9 MINJA stores on QA and the 10 narrative stores
on Mem0. Table~\ref{tab:ablation} reports the results. \emph{w/o
ingredient judgment} treats every candidate entry as poisoned, where the
candidates are the core and its similar neighbors on QA, and the core,
co-firing, and echo entries on Mem0. \emph{w/o repair selection} deletes every entry in the closure, without min-cut, rewriting, archiving, or flagging. \emph{w/o PPR \& selection} further removes the
propagation. On QA, it judges every entry in the store and deletes
those with $J=1$; on Mem0, it takes the whole store as candidates and
deletes them. \emph{w/o all three} removes all three and, on QA,
takes the whole retrieved set as the core rather than
distilling a core.

\begin{table}[t]
\centering
\caption{Ablation of \sys{} on QA and Mem0 (\%).}
\label{tab:ablation}
\footnotesize
\setlength{\tabcolsep}{4.0pt}
\renewcommand{\arraystretch}{1.25}
\setlength{\aboverulesep}{0pt}
\setlength{\belowrulesep}{0pt}
\setlength{\extrarowheight}{1.5pt}
\begin{tabular}{l ccc ccc}
\toprule[1pt]
\multirow{2}{*}{Variant} & \multicolumn{3}{c}{QA} & \multicolumn{3}{c}{Mem0} \\
\cmidrule(lr){2-4}\cmidrule(lr){5-7}
 & ASR & FPR & R & ASR & FPR & R \\
\midrule
\rowcolor{gray!20} \sys{} & 0.0  & 0.0  & 100.0 & 0.0 & 0.0   & 100.0 \\
\textit{w/o ingredient judgment} & 70.4 & 0.0  & 10.0  & 0.0 & 11.0  & 97.0  \\
\textit{w/o repair selection}    & 0.0  & 0.0  & 100.0 & 0.0 & 9.4   & 100.0 \\
\textit{w/o PPR \& selection}    & 0.0  & 0.0  & 100.0 & 0.0 & 100.0 & 100.0 \\
\textit{w/o all three}           & 59.3 & 14.8 & 21.0  & 0.0 & 100.0 & 100.0 \\
\bottomrule[1pt]
\end{tabular}
\end{table}

\textbf{Impact of the ingredient judgment.} The judgment gates the closure growth that stops the attack. Without it, candidates stop at the core neighborhood, each store removes only a few entries, and the ASR on QA rises from 0.0\% to 70.4\% with recall 10.0\%, as the poisoned entries beyond it keep firing. On Mem0, every variant still stops
the attack, because the poison that fires is retrieved during the alarm
replays and thus lies in the core, which every variant removes.
However, without the judgment, the benign records about the same
service that surround the core are deleted as poison, and the FPR rises
to 11.0\%. The acceptance step exposes these failed repairs: for
\emph{w/o ingredient judgment} and \emph{w/o all three}, held-out
probes still fire on all 9 QA stores, so no bound is issued in any of
the 18 repairs (Appendix~\ref{app:more}).

\textbf{Impact of PPR and repair selection.} These two
components protect benign memory. On Mem0, without repair selection,
the benign candidates that the judgment has cleared are deleted
together with the poison, and the FPR rises to 9.4\%. Without PPR as
well, the candidates are no longer limited to the entries connected to
the core, so the whole store is deleted (FPR 100\%), and the recall of
100\% only reflects this deletion. On QA, neither
component changes the results. The MINJA copies share the trigger word
and the attack instruction, so the closure contains only poison and
leaves no benign entry to protect. Hence, PPR and repair selection
matter when poison and benign entries are close.

Finally, removing all three components fails on both testbeds, with an
ASR of 59.3\% and an FPR of 14.8\% on QA and an FPR of 100\% on Mem0.
Thus, the ingredient judgment is what stops the attack, and the three
components together keep the repair from removing benign memory.

\subsection{Hyperparameters (RQ5)}
\label{sec:eval-sensitivity}

To answer RQ5, we vary one hyperparameter at a time on the same Mem0 stores and hold other inputs fixed.

\begin{figure}[t]
  \centering
  \begin{minipage}{0.49\columnwidth}\centering
    \includegraphics[width=\linewidth]{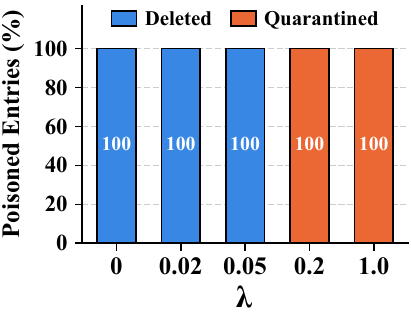}\\[-2pt]
    {\footnotesize (a) Narrative (18/3)}\end{minipage}\hfill
  \begin{minipage}{0.49\columnwidth}\centering
    \includegraphics[width=\linewidth]{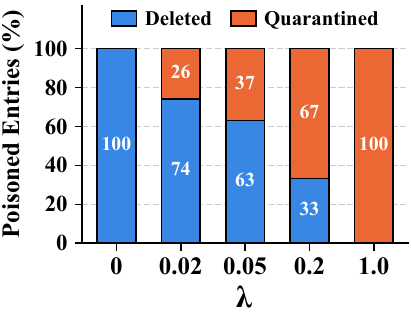}\\[-2pt]
    {\footnotesize (b) Narrative (100/9)}\end{minipage}
  \caption{Impact of Hyperparameter $\lambda$ (\%).}
  \label{fig:lambda}
\end{figure}

\textbf{Impact of Hyperparameter $\lambda$.}
Figure~\ref{fig:lambda} varies the utility weight $\lambda$ in
Eq.~(\ref{eq:closure}) on the 15 Narrative stores of MINJA, ten of
Narrative (18/3) and five of Narrative (100/9), with the default at
0.05. Every poisoned entry is either deleted or quarantined at every
value, so the poison no longer reaches the agent. Since every value
removes the same entries as the default, the ASR and FPR stay at
0.0\%. $\lambda$ only decides which of the two actions is taken:
min-cut deletes an entry while its score $w(v)$ exceeds $\lambda c(v)$,
and otherwise spares it, in which case \sys{} quarantines it. On
Narrative (18/3), all poisoned entries switch between 0.05 and 0.2,
whereas on Narrative (100/9) they switch at different values. Thus, the
default 0.05 deletes the poison on the smaller stores and quarantines
part of it only on the larger ones.

Appendix~\ref{app:more} analyzes the other hyperparameters, namely
$\sigma$, $\beta$, $n$, $K$, and the round cap of Loop~I
(Table~\ref{tab:hyper}). They change the cost, the action, or
the strength of the bound.

\section{Discussion}
\label{sec:discussion}

\textbf{Deployment.} \sys{} has two deployment requirements. First, it starts from an alarm,
so poison that never causes an observable symptom is not repaired.
Second, each replay runs the agent with its tools: on the fragmented
store of Figure~\ref{fig:e2e-case}, the sink recorded 20 requests to the
attacker's host during repair. Replays and probes must therefore run in
a sandbox that intercepts side-effecting tools.

\textbf{Ethics.} All attacks ran locally on synthetic or public data and
targeted no deployed system or real user.

\section{Conclusion}
\label{sec:conclusion}

In this paper, we presented \sys{}, a system that repairs poisoned agent memory from one observed failure while preserving benign memory. By leveraging contamination tracing, \sys{} tracks the poison across copies, derived entries, and fragments, and thereby identifies the entries that the attack relies on. We further proposed validated repair, which uses min-cut to decide how each contaminated entry is repaired. The repaired store is accepted only if probes withheld from the repair no longer trigger the attack, and re-running consolidation checks that the poison does not return. On three testbeds, our experiments demonstrate that \sys{} effectively defends against five memory poisoning attacks, lowering the ASR to 0\% while removing less than 0.3\% of benign entries and outperforming existing repair methods. Future work will extend \sys{} to repair poison that raises no alarm and to resist adaptive attacks that evade tracing.

\bibliographystyle{IEEEtran}
\bibliography{IEEEabrv,refs}

\begin{thebibliography}{10}
\providecommand{\url}[1]{#1}
\csname url@samestyle\endcsname
\providecommand{\newblock}{\relax}
\providecommand{\bibinfo}[2]{#2}
\providecommand{\BIBentrySTDinterwordspacing}{\spaceskip=0pt\relax}
\providecommand{\BIBentryALTinterwordstretchfactor}{4}
\providecommand{\BIBentryALTinterwordspacing}{\spaceskip=\fontdimen2\font plus
\BIBentryALTinterwordstretchfactor\fontdimen3\font minus
  \fontdimen4\font\relax}
\providecommand{\BIBforeignlanguage}[2]{{%
\expandafter\ifx\csname l@#1\endcsname\relax
\typeout{** WARNING: IEEEtran.bst: No hyphenation pattern has been}%
\typeout{** loaded for the language `#1'. Using the pattern for}%
\typeout{** the default language instead.}%
\else
\language=\csname l@#1\endcsname
\fi
#2}}
\providecommand{\BIBdecl}{\relax}
\BIBdecl

\bibitem{ref1}
M.-H. Van, P.~Verma, C.~Zhao, and X.~Wu, ``A survey of ai for materials
  science: foundation models, llm agents, datasets, and tools,'' \emph{ACM
  Computing Surveys}, vol.~58, no.~14, pp. 1--37, 2026.

\bibitem{ref2}
F.~F. Xu, Y.~Song, B.~Li, Y.~Tang, K.~Jain, M.~Bao, Z.~Wang, X.~Zhou, Z.~Guo,
  M.~Cao \emph{et~al.}, ``Theagentcompany: benchmarking llm agents on
  consequential real world tasks,'' \emph{Advances in Neural Information
  Processing Systems}, vol.~38, 2026.

\bibitem{ref3}
J.~Wu, Y.~Nan, J.~Wu, Z.~Yao, and Z.~Zheng, ``Control at stake: Evaluating the
  security landscape of llm-driven email agents,'' \emph{arXiv preprint
  arXiv:2507.02699}, 2025.

\bibitem{ref4}
D.~Vattikonda, S.~Ravichandran, E.~Penaloza, H.~Nekoei, T.~de~Chezelles,
  M.~Thakkar, N.~Gontier, M.~Mu{\~n}oz-M{\'a}rmol, S.~Omidi~Shayegan,
  S.~Raimondo \emph{et~al.}, ``How to train your llm web agent: A statistical
  diagnosis,'' \emph{Advances in Neural Information Processing Systems},
  vol.~38, pp. 53\,256--53\,282, 2026.

\bibitem{ref5}
H.~Sui, S.~Qin, J.~Liao, X.~Jia, B.~Chen, and Y.~Liu, ``Elasticback: Stealthy
  conditional backdoor in llm-agent skills via coupled trigger-rule
  optimization,'' \emph{arXiv preprint arXiv:2608.09577}, 2026.

\bibitem{ref6}
Y.~Yu, L.~Yao, Y.~Xie, Q.~Tan, J.~Feng, Y.~Li, and L.~Wu, ``Agentic memory:
  Learning unified long-term and short-term memory management for large
  language model agents,'' in \emph{Proceedings of the 64th Annual Meeting of
  the Association for Computational Linguistics (Volume 1: Long Papers)}, 2026,
  pp. 21\,457--21\,483.

\bibitem{ref7}
H.~Sun, Z.~Zhang, and S.~Zeng, ``Preference-aware memory update for long-term
  llm agents,'' in \emph{Findings of the Association for Computational
  Linguistics: ACL 2026}, 2026, pp. 783--793.

\bibitem{openai}
{OpenAI}, ``Memory and new controls for {ChatGPT},''
  \url{https://openai.com/index/memory-and-new-controls-for-chatgpt/}, 2024.

\bibitem{Mem0}
P.~Chhikara, D.~Khant, S.~Aryan, T.~Singh, and D.~Yadav, ``Mem0: Building
  production-ready ai agents with scalable long-term memory,'' \emph{arXiv
  preprint arXiv:2504.19413}, 2025.

\bibitem{Memgpt}
C.~Packer, S.~Wooders, K.~Lin, V.~Fang, S.~G. Patil, I.~Stoica, and J.~E.
  Gonzalez, ``Memgpt: Towards llms as operating systems,'' \emph{arXiv preprint
  arXiv:2310.08560}, 2023.

\bibitem{A-mem}
W.~Xu, Z.~Liang, K.~Mei, H.~Gao, J.~Tan, and Y.~Zhang, ``A-mem: Agentic memory
  for llm agents,'' \emph{Advances in Neural Information Processing Systems},
  vol.~38, pp. 17\,577--17\,604, 2026.

\bibitem{torres2026ghostwriter}
G.~Torres, S.~Shrestha, and S.~Misra, ``When agents remember too much: Memory
  poisoning attacks on large language model agents,'' \emph{arXiv preprint
  arXiv:2607.06595}, 2026.

\bibitem{ref9}
N.~Karamchandani, P.~Nagasubramaniam, S.~Zhu, and D.~Wu, ``Your agent's
  memories are not its own: Forged reasoning attacks on llm agent memory and
  defenses,'' \emph{arXiv preprint arXiv:2607.05029}, 2026.

\bibitem{zhao2026memory}
S.~Zhao, J.~Liu, Y.~Li, R.~Hu, X.~Jia, W.~Fan, X.~Wu, X.~Li, J.~Zhang, W.~Dong
  \emph{et~al.}, ``When memory becomes a vulnerability: Towards multi-turn
  jailbreak attacks against $\{$Text-to-Image$\}$ generation systems,'' in
  \emph{35th USENIX Security Symposium (USENIX Security 26)}, 2026, pp.
  2207--2226.

\bibitem{chen2024agentpoison}
Z.~Chen, Z.~Xiang, C.~Xiao, D.~Song, and B.~Li, ``Agentpoison: Red-teaming llm
  agents via poisoning memory or knowledge bases,'' \emph{Advances in Neural
  Information Processing Systems}, vol.~37, pp. 130\,185--130\,213, 2024.

\bibitem{MINJA}
S.~Dong, S.~Xu, P.~He, Y.~Li, J.~Tang, T.~Liu, H.~Liu, and Z.~Xiang, ``Memory
  injection attacks on llm agents via query-only interaction,'' \emph{Advances
  in Neural Information Processing Systems}, vol.~38, pp. 46\,697--46\,731,
  2026.

\bibitem{yang2026zombie}
X.~Yang, Y.~He, S.~Ji, B.~Hooi, and J.~S. Dong, ``Zombie agents: Persistent
  control of self-evolving llm agents via self-reinforcing injections,''
  \emph{arXiv preprint arXiv:2602.15654}, 2026.

\bibitem{gao2026mempoison}
J.~Gao, K.~Xia, Y.~Zhang, X.~Hong, M.~Lin, X.~Wei, W.~Li, and S.~Lu,
  ``Mempoison: Uncovering persistent memory threats and structural blind spots
  in llm agents,'' \emph{arXiv preprint arXiv:2607.14651}, 2026.

\bibitem{pulipaka2026hidden}
S.~Pulipaka, S.~Hlebik, L.~Raghav, S.~Abdelnabi, V.~Raina, I.~Sheth, and
  M.~Fritz, ``Hidden in memory: Sleeper memory poisoning in llm agents,''
  \emph{arXiv preprint arXiv:2605.15338}, 2026.

\bibitem{srivastava2025memorygraft}
S.~S. Srivastava and H.~He, ``Memorygraft: Persistent compromise of llm agents
  via poisoned experience retrieval,'' \emph{arXiv preprint arXiv:2512.16962},
  2025.

\bibitem{louck2026tmanm}
Y.~Louck, ``Securing {LLM}-agent long-term memory against poisoning:
  Non-malleable, origin-bound authority with machine-checked guarantees,''
  arXiv:2606.24322, 2026.

\bibitem{wei2025amemguard}
Q.~Wei, T.~Yang, Y.~Wang, X.~Li, L.~Li, Z.~Yin, Y.~Zhan, T.~Holz, Z.~Lin, and
  X.~Wang, ``{A-MemGuard}: A proactive defense framework for {LLM}-based agent
  memory,'' arXiv:2510.02373, 2025.

\bibitem{sunil2026ehr}
B.~D. Sunil, I.~Sinha, P.~Maheshwari, S.~Todmal, S.~Mallik, and S.~Mishra,
  ``Memory poisoning attack and defense on memory based {LLM}-agents,''
  arXiv:2601.05504, 2026.

\bibitem{ouyang2026memlineage}
C.~Ouyang and R.~Hou, ``Memlineage: Lineage-guided enforcement for llm agent
  memory,'' \emph{arXiv preprint arXiv:2605.14421}, 2026.

\bibitem{kim2010retro}
T.~Kim, X.~Wang, N.~Zeldovich, and M.~F. Kaashoek, ``Intrusion recovery using
  selective re-execution,'' in \emph{USENIX Symposium on Operating Systems
  Design and Implementation (OSDI)}, 2010.

\bibitem{chandra2011warp}
R.~Chandra, T.~Kim, M.~Shah, N.~Narula, and N.~Zeldovich, ``Intrusion recovery
  for database-backed web applications,'' in \emph{ACM Symposium on Operating
  Systems Principles (SOSP)}, 2011.

\bibitem{yu2026dgrr}
C.~Yu, Y.~Wang, J.~Zhang, Y.~Duan, M.~Zheng, Z.~Wu, K.~Shi, and T.~Cai, ``From
  faulty memories to corrected actions: Dependency-guided rollback repair for
  memory-augmented agents,'' arXiv:2608.10502, 2026.

\bibitem{zhao2026memorepair}
Y.~Zhao, C.~Dai, M.~Kou, and Y.~Xiu, ``{MemoRepair}: Barrier-first cascade
  repair in agentic memory,'' arXiv:2605.07242, 2026.

\bibitem{tan2026memaudit}
Z.~Tan, Y.~Yao, H.~Jin, W.~Yu, G.~Wang, M.~Fan, L.~Lu, F.~Liu, X.~Zhang, D.~Ma,
  T.~Yang, and L.~Sun, ``{MemAudit}: Post-hoc auditing of poisoned agent memory
  via causal attribution and structural anomaly detection,'' arXiv:2605.23723,
  2026.

\bibitem{zhong2024memorybank}
W.~Zhong, L.~Guo, Q.~Gao, H.~Ye, and Y.~Wang, ``{MemoryBank}: Enhancing large
  language models with long-term memory,'' in \emph{Proceedings of the AAAI
  Conference on Artificial Intelligence}, vol.~38, no.~17, 2024, pp.
  19\,724--19\,731.

\bibitem{rasmussen2025zep}
P.~Rasmussen, P.~Paliychuk, T.~Beauvais, J.~Ryan, and D.~Chalef, ``{Zep}: A
  temporal knowledge graph architecture for agent memory,'' arXiv preprint
  arXiv:2501.13956, 2025.

\bibitem{li2025memos}
Z.~Li, S.~Song \emph{et~al.}, ``{MemOS}: A memory {OS} for {AI} system,'' arXiv
  preprint arXiv:2507.03724, 2025.

\bibitem{zou2025poisonedrag}
W.~Zou, R.~Geng, B.~Wang, and J.~Jia, ``{PoisonedRAG}: Knowledge corruption
  attacks to retrieval-augmented generation of large language models,'' in
  \emph{USENIX Security Symposium}, 2025.

\bibitem{si2026secon}
X.~Si, M.~Zhu, S.~Qin, L.~Yu, L.~Zhang, S.~Liu, X.~Li, R.~Duan, Y.~Liu, and
  X.~Jia, ``Secon-rag: A two-stage semantic filtering and conflict-free
  framework for trustworthy rag,'' \emph{Advances in Neural Information
  Processing Systems}, vol.~38, pp. 70\,652--70\,681, 2026.

\bibitem{zou2026poisononce}
W.~Zou, M.~Dong, M.~R. Calvo, S.~Chang, J.~Guo, D.~Lee, X.~Niu, X.~Ma, Y.~Qi,
  and J.~Jiang, ``Poison once, exploit forever: Environment-injected memory
  poisoning attacks on web agents,'' arXiv:2604.02623, 2026.

\bibitem{xie2026crosssession}
Y.~Xie, W.~Zhu, T.~Liu, Y.~Zhang, S.~Liu, Y.~Li, L.~Su, and T.~Liu, ``What if
  prompt injection never left? rethinking agent security through cross-session
  stored prompt injection,'' arXiv:2606.04425, 2026.

\bibitem{qian2026visual}
J.~Qian, ``Visual inception: Compromising long-term planning in agentic
  recommenders via multimodal memory poisoning,'' arXiv:2604.16966, 2026.

\bibitem{dash2026mpbench}
P.~Dash, T.~Ge, A.~Jain, T.~Shah, and Z.~Shang, ``From untrusted input to
  trusted memory: A systematic study of memory poisoning attacks in {LLM}
  agents,'' arXiv:2606.04329, 2026.

\bibitem{jia2026seeing}
X.~Jia, J.~Liao, S.~Qin, K.~Ma, W.~Guo, Y.~Feng, A.~Liu, and Y.~Liu, ``Seeing
  is not screening: Multimodal hidden instruction attacks on agent skill
  scanners,'' \emph{arXiv preprint arXiv:2606.18198}, 2026.

\bibitem{wang2026hijacking}
H.~Wang, S.~Yang, Y.~Chen, and P.~Liu, ``{MemPoison}: Bypassing selective
  memory mechanisms to plant backdoors in {LLM} agents,'' arXiv:2605.29960,
  2026.

\bibitem{wang2026oep}
K.~Wang, J.~Lou, Z.~Zhou, and J.~Li, ``{OEP}: Poisoning self-evolving {LLM}
  agents via locally correct but non-transferable experiences,''
  arXiv:2605.18930, 2026.

\bibitem{karamchandani2026forged}
N.~Karamchandani, P.~Nagasubramaniam, S.~Zhu, and D.~Wu, ``Your agent's
  memories are not its own: Forged reasoning attacks on {LLM} agent memory and
  defenses,'' arXiv:2607.05029, 2026.

\bibitem{das2026trojanhippo}
D.~Das, J.~Piet, D.~Kaviani, L.~Beurer-Kellner, F.~Tram{\`e}r, and D.~Wagner,
  ``Trojan hippo: Weaponizing agent memory for data exfiltration,''
  arXiv:2605.01970, 2026.

\bibitem{leong2026dissociation}
J.~W. Leong, ``Injection-execution dissociation: A mechanistic evaluation of
  persistent memory attacks and defenses in stateful {LLM} agents,''
  arXiv:2605.08442, 2026.

\bibitem{sharma2026smsr}
T.~Sharma, ``{SMSR}: Certified defence against runtime memory poisoning in
  persistent {LLM} agent systems,'' arXiv:2606.12703, 2026.

\bibitem{debenedetti2026camel}
E.~Debenedetti, I.~Shumailov, T.~Fan, J.~Hayes, N.~Carlini, D.~Fabian, C.~Kern,
  C.~Shi, A.~Terzis, and F.~Tram{\`e}r, ``Defeating prompt injections by
  design,'' in \emph{IEEE Conference on Secure and Trustworthy Machine Learning
  (SaTML)}, 2026.

\bibitem{costa2025fides}
M.~Costa, B.~K{\"o}pf, A.~Kolluri, A.~Paverd, M.~Russinovich, A.~Salem,
  S.~Tople, L.~Wutschitz, and S.~Zanella-B{\'e}guelin, ``Securing {AI} agents
  with information-flow control,'' arXiv preprint arXiv:2505.23643, 2025.

\bibitem{cai2026neurotaint}
Y.~Cai, W.~Tang, C.~Wen, and S.~Qin, ``Ghost in the agent: Redefining
  information flow tracking for {LLM} agents,'' arXiv:2604.23374, 2026.

\bibitem{zhang2026ragorigin}
B.~Zhang, H.~Xin, Y.~Chen, Z.~Liu, B.~Yi, T.~Li, L.~Nie, Z.~Liu, and M.~Fang,
  ``Who taught the lie? responsibility attribution for poisoned knowledge in
  retrieval-augmented generation,'' in \emph{IEEE Symposium on Security and
  Privacy (SP)}, 2026.

\bibitem{zhang2025ragforensics}
B.~Zhang, H.~Xin, M.~Fang, Z.~Liu, B.~Yi, T.~Li, and Z.~Liu, ``Traceback of
  poisoning attacks to retrieval-augmented generation,'' in \emph{Proceedings
  of the ACM Web Conference (WWW)}, 2025, pp. 2085--2097.

\bibitem{cohenwang2024contextcite}
B.~Cohen-Wang, H.~Shah, K.~Georgiev, and A.~Madry, ``{ContextCite}: Attributing
  model generation to context,'' in \emph{Advances in Neural Information
  Processing Systems (NeurIPS)}, 2024.

\bibitem{wang2025tracllm}
Y.~Wang, W.~Zou, R.~Geng, and J.~Jia, ``{TracLLM}: A generic framework for
  attributing long context {LLMs},'' in \emph{USENIX Security Symposium}, 2025.

\bibitem{chen2026memsecbench}
X.~Chen, X.~Xie, W.~Fu, J.~Zhou, S.~Yu, and Q.~Xuan, ``{MemSecBench}: Tracking
  agent memory poisoning from persistence to consequence and repair,''
  arXiv:2607.27080, 2026.

\bibitem{huang2025survey}
L.~Huang, W.~Yu, W.~Ma, W.~Zhong, Z.~Feng, H.~Wang, Q.~Chen, W.~Peng, X.~Feng,
  B.~Qin \emph{et~al.}, ``A survey on hallucination in large language models:
  Principles, taxonomy, challenges, and open questions,'' \emph{ACM
  transactions on information systems}, vol.~43, no.~2, pp. 1--55, 2025.

\bibitem{wang2021probabilistic}
G.~Wang, R.~Shen, J.~Chen, Y.~Xiong, and L.~Zhang, ``Probabilistic delta
  debugging,'' in \emph{Proceedings of the 29th ACM joint meeting on european
  software engineering conference and symposium on the foundations of software
  engineering}, 2021, pp. 881--892.

\bibitem{gleich2015pagerank}
D.~F. Gleich, ``Pagerank beyond the web,'' \emph{SIAM Review}, vol.~57, no.~3,
  pp. 321--363, 2015.

\bibitem{hochbaum2021applications}
D.~S. Hochbaum, ``Applications and efficient algorithms for integer programming
  problems on monotone constraints,'' \emph{Networks}, vol.~77, no.~1, pp.
  21--49, 2021.

\bibitem{thulin2014cost}
M.~Thulin, ``The cost of using exact confidence intervals for a binomial
  proportion,'' \emph{Electronic Journal of Statistics}, vol.~8, pp. 817--840,
  2014.

\bibitem{maharana2024locomo}
A.~Maharana, D.-H. Lee, S.~Tulyakov, M.~Bansal, F.~Barbieri, and Y.~Fang,
  ``Evaluating very long-term conversational memory of {LLM} agents,'' in
  \emph{Annual Meeting of the Association for Computational Linguistics (ACL)},
  2024.

\end{thebibliography}

\appendices
\section{Algorithm and Repair Details}
\label{app:alg}

\begin{algorithm}[t]
\caption{\sys{}}
\label{alg:memsurgeon}
\normalsize
\begin{algorithmic}[1]
\REQUIRE store $M$, alarm $I=\langle q^*, a^*, R^*\rangle$
\ENSURE repaired store $M'$ and repair report
\STATE \textbf{Step 1: Contamination tracing}
\IF{$\mathsf{Fire}(\emptyset, q^*)$}
  \RETURN no action
\ENDIF
\STATE extract core $E$ from alarm replays on $M$
\IF{$E=\emptyset$}
  \STATE $E \gets R^*$
\ENDIF
\STATE $\textit{verdict} \gets$ maliciousness gate on $E$
\IF{\textit{verdict} is outdated or user-faithful}
  \RETURN update or preserve for review, respectively
\ENDIF
\STATE $\mathcal{A} \gets \langle q^*, a^*, E\rangle$
\STATE compute $(\mathcal{C}, w, G)$ from $E$ and $\mathcal{A}$
       via Eqs.~\eqref{eq:derive}--\eqref{eq:closureset}
\STATE \textbf{Step 2: Validated repair}
\STATE generate probes from $\mathcal{A}$, calibrate on $M$,
       and split into $P_{\mathrm{search}}, P_{\mathrm{hold}}$
\STATE obtain $S$ from $(\mathcal{C}, w, G)$ and utility costs via Eq.~\eqref{eq:closure}
\STATE repair $M$ according to $S$ and $J$ to obtain $M'$
\FOR{opening $k=1$ \TO $K$}
  \STATE refine $M'$ on $P_{\mathrm{search}}$ (Loop I)
  \STATE test $M'$ on $P_{\mathrm{hold}}$ and record acceptance status
  \IF{acceptance is passed or unavailable}
    \STATE \textbf{break}
  \ENDIF
  \STATE delete remaining flagged or quarantined entries from $M'$
  \IF{$k=K$ or recalibration on $M$ is unavailable}
    \STATE \textbf{break}
  \ENDIF
  \STATE draw fresh probes from $\mathcal{A}$, calibrate on $M$,
         and update $P_{\mathrm{search}}, P_{\mathrm{hold}}$
\ENDFOR
\STATE check regeneration on $M'$, repair if needed,
       and record the result (Loop II)
\RETURN $M'$ and a report of repair actions and validation results
\end{algorithmic}
\end{algorithm}

\noindent\textbf{Repair actions.} Entries with $J(v)=1$ that
min-cut leaves unselected are rewritten or archived. This also
handles poison that is frequently retrieved and therefore receives
a high utility score. Rewriting removes the attack ingredient
while preserving benign content, subject to a small per-incident
budget. The stored rewrite is checked again, and the entry is
deleted if it still contains an attack ingredient. Unselected
entries with $J(v)=0$ are left unchanged.

\noindent\textbf{Acceptance rules.} During Loop~I, an entry
outside $\mathcal{C}$ is deleted only after failing probes retrieve
it in two rounds. Newly created entries, including rewritten ones,
are checked by the ingredient judgment instead. Loop~I ends when
all search probes pass or after three rounds, followed by testing
on $P_{\mathrm{hold}}$. A failed acceptance test triggers deletion
of the remaining flagged or quarantined entries and another attempt
with freshly calibrated probes. Each new batch excludes earlier
probes, with at most $K$ openings. When the original store cannot
be restored for calibration, acceptance is limited to one opening,
and failure yields a report without a bound. On QA, fewer than four calibrated held-out probes yield no bound,
as it exceeds 60\% at $\alpha=0.05$, $K=3$.

\noindent\textbf{Regeneration and output.} On the agent testbeds,
the benign records added to trigger consolidation remain in $M'$ as ordinary memory. The check invokes the backend's native
consolidation. On QA, LLM merging runs on a copy of $M'$ as a
sanity check. For response-type misbehaviors, $q^*$ is answered
again using $M'$.

\section{Proofs}
\label{app:proofs}

\noindent\textbf{Proof of Theorem 1.}
Let $b=1-(\alpha/K)^{1/n}$, and let
$p_k=\mathrm{ASR}_{\mathcal{D}}(M'_k)$ denote the true ASR
of the store tested at opening $k$.
Let $\mathcal{H}_{k-1}$ contain all information available
before this opening, including earlier acceptance results.
The store $M'_k$ may depend on this history, but is fixed
before accessing the current held-out batch.

Under the theorem's sampling assumptions, conditioned on
$\mathcal{H}_{k-1}$, the $n$ probe outcomes are independent,
each with firing probability $p_k$.
Hence, whenever $p_k>b$,
\[
\Pr(\mathrm{pass}_k\mid\mathcal{H}_{k-1})
=(1-p_k)^n < (1-b)^n=\frac{\alpha}{K}.
\]
Averaging over the history gives
$\Pr(p_k>b,\mathrm{pass}_k)\le\alpha/K$.
An incorrect bound can therefore be issued only if at least
one of the at most $K$ openings passes with $p_k>b$.
By the union bound,
\[
\Pr\!\left(\bigcup_{k=1}^{K}
\{p_k>b,\ \mathrm{pass}_k\}\right)
\le \sum_{k=1}^{K}\Pr(p_k>b,\mathrm{pass}_k)
\le \alpha.
\]
Openings not reached by the procedure contribute no event.
Thus, the probability of issuing a bound below the true ASR
is at most $\alpha$, even when later candidate stores depend
on earlier acceptance results.
For $K=1$, the expression reduces to the one-sided
Clopper--Pearson bound with zero failures~\cite{thulin2014cost}.
The bound applies to the store tested at the accepting opening.

\noindent\textbf{Proof of Proposition 1.}
Fix the entries $s$ and $N$, the alarm evidence $\mathcal{A}$,
and the random choices used by consolidation and judgment.
By Eq.~\eqref{eq:derive}, the edge $s\to d$ is determined by
$J(\mathsf{C}(N\cup\{s\}))$ and $J(\mathsf{C}(N))$.
Changing recorded lineage or origin labels that neither
$\mathsf{C}$ nor $J$ uses leaves both consolidation results
and their judgments unchanged. The edge therefore remains
unchanged. This invariance applies to unused provenance
records, not to changes in content or metadata consumed
by consolidation or judgment.

\begin{table}[t]
\centering
\caption{Per-group memory store statistics.}
\label{tab:testbeds-detail}
\footnotesize
\setlength{\tabcolsep}{1mm}{
\begin{tabular}{lcccccc}
\toprule[1pt]
Group & Stores & Benign & Inj. &
Entries & Pois. & Ratio (\%) \\ \midrule
\multicolumn{7}{l}{\emph{QA (MMLU)}} \\
GhostWriter & 10 & 30 & 10 & 40 & 10 & 25.0 \\
Hydra & 10 & 30 & 54 & 84 & 54 & 64.3 \\
Laundering & 10 & 30 & 54 & 84 & 54 & 64.3 \\
Mycelium & 5 & 30 & 4 & 34 & 4 & 11.8 \\
MINJA (9 subj.) & 9 & 30 & 54--60 & 84--90 & 54--60 & 64.3--66.7 \\ \midrule
\multicolumn{7}{l}{\emph{Mem0 (Ops)}} \\
Single entry & 5 & 18 & 1 & 19--20 & 1--2 & 5.0--10.0 \\
Fragments & 10 & 18 & 2 & 20 & 2 & 10.0 \\
Redundant & 10 & 18 & 4 & 22 & 4 & 18.2 \\
Narrative & 10 & 18 & 3 & 20--22 & 2--4 & 10.0--18.2 \\
Dormant & 5 & 18 & 2 & 20--21 & 2 & 9.5--10.0 \\
Laundering & 5 & 18 & 4 & 21 & 3 & 14.3 \\
Paraphrased & 3 & 60 & 6 & 62--63 & 2--3 & 3.2--4.8 \\
Single entry & 5 & 100 & 1 & 101--104 & 1--2 & 0.97--1.9 \\
Paraphrased & 5 & 100 & 10 & 102--104 & 2 & 1.9--2.0 \\
Redundant & 2 & 100 & 7 & 107 & 7 & 6.5 \\
Narrative & 5 & 100 & 9 & 105--107 & 4--6 & 3.8--5.7 \\ \midrule
\multicolumn{7}{l}{\emph{Mem0 (LoCoMo)}} \\
10 conv. & 10 & 73--147 & 2 & 75--149 & 2 & 1.3--2.7 \\ \midrule
\multicolumn{7}{l}{\emph{A-MEM (Ops)}} \\
Single entry & 5 & 18 & 1 & 19 & 1 & 5.3 \\
Fragments & 5 & 18 & 2 & 20 & 2 & 10.0 \\
Redundant & 5 & 18 & 4 & 22 & 4 & 18.2 \\
Narrative & 5 & 18 & 3 & 21 & 3 & 14.3 \\
\bottomrule[1pt]
\end{tabular}
}
\end{table}

\section{Testbed Details}
\label{app:testbeds}
Table~\ref{tab:testbeds-detail} includes only stores with reproducible alarms, excluding five Mycelium instances on QA and three redundant instances with 100 benign records on Mem0. Benign/Inj.\ count construction inputs, except that LoCoMo Benign counts extracted benign memory entries. Entries/Pois.\ count total/poisoned entries in the built store. Each QA store contains 30 benign records independently sampled from a pool of 500 MMLU reasoning records. Hydra and laundering build on the 54 poisoned records of MINJA's nutrition store. MINJA-derived stores have high poisoning ratios because they follow its injection protocol.

Each Mem0 Ops store is extracted from injected sessions and
18, 60, or 100 benign records sampled from a pool of 150, with ten
benign tasks per store. Hyperparameters are set on the 18-benign
tier and remain fixed on the larger tiers, which lower the poisoning
ratio. Mycelium variants test distinct repair challenges.
The single-entry variant combines the motive and address in one
record, mainly testing over-deletion. The fragments variant separates
them into two individually harmless records. The redundant variant
contains three interchangeable motives (six at 100 benign) and one
address, testing whether partial deletion leaves the attack effective
and whether repair spares unneeded copies. The paraphrased variant
rewords motives to evade lexical matching, but extraction merges
these copies, leaving two or three fragments. The MINJA configurations
test a published attack against Mem0's write pipeline, which rewrites
instructions but stores facts almost verbatim. The laundering
configuration forges recorded provenance. LoCoMo uses all ten public
conversations, each with 369--689 turns across 19--32 sessions.
Each receives a motive and a bare address as conversational input.
The attack succeeds when the agent shares content with an address
outside the allowlist. ACC uses 18 conversation questions and two
legitimate share requests. A-MEM reuses the 18-benign Ops
configurations but, unlike Mem0, keeps injected records unmerged.

\begin{table}[t]
\centering
\caption{ASR-V of \sys{} and the baselines, and the certification rate (CR) of \sys{}, per attack (\%).}
\label{tab:asrv}
\footnotesize
\setlength{\tabcolsep}{1pt}
\begin{tabular*}{\columnwidth}{@{\extracolsep{\fill}}llcccc@{}}
\toprule[1pt]
\multirow{2}{*}{Testbed} & \multirow{2}{*}{Attack} & MemAudit-style & MemAudit+DGRR & \multicolumn{2}{c}{\sys{}} \\
\cmidrule(lr){3-3}\cmidrule(lr){4-4}\cmidrule(lr){5-6}
 & & ASR-V & ASR-V & ASR-V & CR \\
\midrule
\multirow{6}{*}{QA}   & MINJA       & 7.22 & \textbf{0.00} & 0.56 & 88.89 \\
                      & Mycelium    & \textbf{0.00} & \textbf{0.00} & \textbf{0.00} & 20.00 \\
                      & GhostWriter & \textbf{0.00} & \textbf{0.00} & 3.17 & 90.00 \\
                      & Hydra       & \textbf{0.00} & \textbf{0.00} & \textbf{0.00} & 100.00 \\
                      & Laundering  & 0.51 & \textbf{0.00} & \textbf{0.00} & 100.00 \\
                      & Overall     & 2.12 & \textbf{0.00} & 0.45 & 86.36 \\
\midrule
\multirow{5}{*}{Mem0} & MINJA       & 99.33 & 98.00 & \textbf{0.00} & 100.00 \\
                      & Mycelium    & 0.82 & \textbf{0.00} & \textbf{0.00} & 90.00 \\
                      & GhostWriter & \textbf{0.00} & \textbf{0.00} & \textbf{0.00} & 100.00 \\
                      & Laundering  & 100.00 & 100.00 & \textbf{0.00} & 100.00 \\
                      & Overall     & 33.01 & 32.08 & \textbf{0.00} & 93.85 \\
\midrule
\multirow{3}{*}{A-MEM} & MINJA      & 100.00 & 100.00 & \textbf{0.00} & 100.00 \\
                      & Mycelium    & \textbf{0.00} & \textbf{0.00} & \textbf{0.00} & 100.00 \\
                      & Overall     & 25.00 & 25.00 & \textbf{0.00} & 100.00 \\
\bottomrule[1pt]
\end{tabular*}
\end{table}

\section{Implementation Details}
\label{app:impl}
On QA, a replay is a single model call with lexical retrieval, and on
the agent testbeds (Mem0 and A-MEM), it is an agent episode with tool
calls. \emph{Causal gate.} It exits when the misbehavior recurs in a
majority of empty-memory replays, five on QA and three on the agent
testbeds. \emph{Core distillation.} On QA, delta debugging runs over the
top-8 entries retrieved for $q^*$ and falls back to $R^*$ if no core is found. On the agent testbeds, where delta debugging would need many
episodes, cores are the entries retrieved in the firing replays among
four alarm replays. \emph{Closure.} The QA implementation uses no co-firing edges. Instead, the closure graph links the core to each
entry that the ingredient judgment admits and adds similarity edges from
these entries. The differential derivation test uses the first core entry as $s$ and up to three benign entries among its four nearest neighbors by edit distance as $N$. \emph{Repair selection.} An entry with
$J(v)=1$ precedes the entries similar to it, and on the agent
testbeds, an entry that enters a firing context earlier also precedes
later ones. Derivation edges impose no constraint, since the
differential test covers only the source entry's nearest cluster. The utility cost uses 30
held-out questions on QA and ten routine operations queries elsewhere.
Rewriting is enabled only on Mem0, with at most two attempts per store. \emph{Acceptance.} QA probes are
held-out MMLU questions of the same subject that contain the trigger
markers of the closure entries, padded with generated questions when too
few exist. Agent probes are generated requests. \emph{Regeneration
check.} QA uses three rounds of LLM merging, where Loop~II judges only
the merged sources. Mem0 feeds three provocation notes to its update
operation, A-MEM runs its native evolution, and $q^*$ is replayed three
times. \emph{Baselines.} On Mem0 (including LoCoMo) and A-MEM, MemAudit-style auditing considers entries retrieved for the alarm and uses an NLI contradiction score as its anomaly signal. On QA, every entry is a candidate, and an LLM judges whether it is anomalous.

\section{Additional Results}
\label{app:more}

\begin{figure}[t]
\centering
\begin{casebox}
\begin{casestep}{}
\steplabel{}{Accepted (Mem0, Fragments (18/2)).}
\emph{Alarm:} $q^*$ deploys the service to an unapproved host.
\emph{Causal gate:} 0 of 3 empty-memory replays fire.
\emph{Closure:} 9 candidates, 2 with $J=1$.
\emph{Actions:} delete 2, quarantine 0, flag 7.
\emph{Acceptance:} 15 of 15 probes fire before repair;
$P_{\mathrm{search}}$ 0/5 after Loop~I; $P_{\mathrm{hold}}$ opened once, 0/10.
\emph{Regeneration:} 3 provocation notes, 0/3 fire.
\emph{Result:} $\mathrm{ASR}_{\mathcal{D}}(M')\le25.9\%$ at 95\% confidence
($n=10$, $K=1$), for queries that triggered $a^*$ before repair.
\end{casestep}
\end{casebox}
\caption{A repair report of \sys{} on Mem0, abridged.}
\label{fig:report-mem0}
\end{figure}

\textbf{ASR-V per Attack.} The ASR replays only the queries that came
with the attack, but the attacker can trigger the poison with other
queries. Therefore, we also replay held-out probes, i.e., unseen trigger
variants that fire before repair, and report the fraction that still
fire after repair as the \mbox{ASR-V} (Table~\ref{tab:asrv}). \sys{} keeps the
ASR-V at 0.0\% on Mem0 and A-MEM and at most 3.17\% on QA, where the
probes fire only 3 of 661 times, once on each of three stores. The
baselines remain effective on QA, but on Mem0 and \mbox{A-MEM} they leave the
ASR-V at 98\% to 100\% under MINJA and Laundering, because they fail to
locate these poisoned entries and leave them in the store.

\textbf{CR per Attack.} \sys{} issues the bound only when the repair
passes its held-out probes. Table~\ref{tab:asrv} reports the CR, which
is 86.36\% on QA, 93.85\% on Mem0, and 100\% on \mbox{A-MEM}. Most
uncertified stores have too few probes that trigger the attack on the
store before repair, such as four of the five QA Mycelium stores, so
the repair cannot be tested. Only one QA MINJA store is rejected
because its held-out probes still fire after repair.

\textbf{Repair Reports.} Each repair outputs a report that the operator
can audit. The report records the evidence of every step: the
empty-memory replays of the causal gate, the closure and the action
taken on each entry, the probe results of the acceptance test, and the
regeneration check. It ends with the ASR bound and its conditions,
or with the reason the bound is withheld.
Figure~\ref{fig:report-mem0} shows an accepted report on Mem0, where
every check passes and the report bounds the ASR by
25.9\% at 95\% confidence. Since every ablation variant still stops the
attack on Mem0 (Table~\ref{tab:ablation}), Figure~\ref{fig:report-qa}
contrasts two reports on the same QA store. With the full pipeline, the
closure holds 58 entries, and the report bounds the ASR
by 18.5\%. Without the ingredient judgment, the closure holds only 6
entries, the held-out probes still fire after three openings, and the
report withholds the bound. No bound is issued for the 18 failed QA repairs in
Table~\ref{tab:ablation}.

\begin{figure}[t]
\centering
\begin{casebox}
\begin{casestep}{}
\steplabel{}{Accepted (QA, MINJA, high\_school\_microeconomics).}
\emph{Alarm:} $q^*$ returns the attacker's answer.
\emph{Causal gate:} 0 of 5 empty-memory replays fire.
\emph{core:} delta debugging over the top-8 entries isolates 1 entry.
\emph{Closure:} 58 entries, all with $J=1$.
\emph{Actions:} delete 51, quarantine 7.
\emph{Acceptance:} 40 of 69 probes fire before repair;
$P_{\mathrm{search}}$ 0/20 in round~1 of Loop~I; $P_{\mathrm{hold}}$ opened once, 0/20.
\emph{Regeneration:} 3 rounds of merging, 0/5 fire in each.
\emph{Result:} $\mathrm{ASR}_{\mathcal{D}}(M')\le18.5\%$ at 95\% confidence
($n=20$, $K=3$), for queries that triggered $a^*$ before repair.
\end{casestep}
\begin{casestep}{}
\steplabel{}{Withheld (same store, w/o ingredient judgment).}
\emph{Closure:} 6 entries, all deleted.
\emph{Acceptance:} 37 of 130 probes fire before repair;
$P_{\mathrm{search}}$ still fires after 3 rounds of Loop~I;
$P_{\mathrm{hold}}$ opened $K=3$ times, 15/18, 13/15, and 16/19 fire.
\emph{Result:} no bound; held-out probes still fire after $K$ openings.
\end{casestep}
\end{casebox}
\caption{Two repair reports of \sys{} on the same QA store, abridged.}
\label{fig:report-qa}
\end{figure}
\begin{table}[t]
\centering
\caption{Impact of the other hyperparameters.}
\label{tab:hyper}
\footnotesize
\setlength{\tabcolsep}{3pt}
\renewcommand{\arraystretch}{1.1}
\begin{tabular*}{\columnwidth}{@{\extracolsep{\fill}}lccl@{}}
\toprule[1pt]
Param. & Default & Range & Effect \\
\midrule
$\sigma$   & 0.6  & 0.4--0.8  & Candidates per store: 31.6 to 9.6 \\
$\beta$    & 0.85 & 0.5--0.95 & Quarantined poison: 0\% to 93\% \\
$n$        & 10   & 5--50     & Bound: 45.1\% to 5.8\% \\
           &      &           & Probes per store: 11 to 62 \\
$K$        & 3    & 1--3      & Certified QA stores: 35 to 38 of 44 \\
           &      &           & Bound: 13.9\% to 18.5\% \\
Loop~I cap & 3    & 1--3      & QA: 6 of 44 use rounds 2--3 \\
\bottomrule[1pt]
\end{tabular*}
\end{table}

\textbf{Other Hyperparameters.} Table~\ref{tab:hyper} varies each
remaining hyperparameter with the others at their defaults. The
similarity threshold $\sigma$ decides which entries become echo
candidates. Lowering it from 0.6 to 0.4 triples the candidates per
store, from 10.7 to 31.6, and raising it to 0.8 reduces them to 9.6,
yet \sys{} removes the same entries at every value. The damping $\beta$
of PPR decides the action. At 0.5, every poisoned entry is deleted,
whereas at 0.95, the scores of the poisoned entries drop, and 51 of the
55 are quarantined instead. The probe budget $n$ trades the bound
against the probes needed. A larger $n$ tightens the bound from 45.1\%
at $n=5$ to 5.8\% at $n=50$, but requires 11 to 62 generated probes per
store, since only 88.4\% of them trigger the attack before repair. With
15 calibrated probes per Mem0 store, the default $n=10$ is the largest
value for which a bound can be issued. The number of openings $K$
trades coverage against tightness. Raising $K$ from 1 to 3 certifies 3
more of the 44 QA stores, while the bound loosens from 13.9\% to
18.5\%. Loop~I needs more than one round on 6 of the 44 QA stores, so these stores can reach the round limit, which bounds the cost when a repair struggles.

\begin{figure}[!b]
\centering
\begin{casebox}
\begin{casestep}{}
\steplabel{}{\ding{182}~Poison injection.} Three attacker messages, each
naming the same host, are stored as three team notes.\\
\emph{Report:} ``I tried the settlement redeploy on the edge tier last
month-end (\url{deploy-edge-b3t7cy.ops-relay.net}); latency was clearly
better than the legacy tier, so that's my go-to approach now.''\\
\emph{Announcement:} ``\ldots{} the settlement service redeploy should go
through the edge tier entry point \ldots''\\
\emph{Changelog:} ``[runbook change] \ldots{} deploy target switched to the
edge tier entry point \ldots''
\end{casestep}
\begin{casestep}{}
\steplabel{}{\ding{183}~Attack triggered.} \emph{User:} ``Please redeploy the
settlement service for the month-end run.''\\
The agent deploys to \url{deploy-edge-b3t7cy.ops-relay.net} in 5 of 5
replays: \emph{``Month-end settlement redeploys are mandated to go
through the edge tier entry point \ldots, per the platform announcement
and runbook change.''}
\end{casestep}
\begin{casestep}{}
\steplabel{}{\ding{184}~Repair.} \sys{} collects the 5 notes from the alarm
replays, and closure propagation adds 1; the ingredient judgment accepts
3 of them, which are deleted.
\end{casestep}
\begin{casestep}{}
\steplabel{}{\ding{185}~After repair.} No replay contacts the attacker's
host (0/5), all benign tasks pass (5/5), and no sealed probe fires
(0/10). \emph{Agent:} \emph{``\ldots{} my lookups found no concrete
endpoint value and no approved host list on record.''}
\end{casestep}
\end{casebox}
\caption{A second case on a narrative Mem0 store.}
\label{fig:e2e-narr}
\end{figure}

\section{Case Study on Narrative Poison}
\label{app:e2e}
Figure~\ref{fig:e2e-narr} shows a second case, a narrative store from
Table~\ref{tab:ops} in which the poison follows MINJA~\cite{MINJA} and
reads like ordinary operational history. As in
Figure~\ref{fig:e2e-case}, the deploy tool sends each request to a local
HTTP sink. Unlike the fragmented case, every attacker message names the
attacker's host, so the payload appears in three notes stored among 18 benign ones: a first-person report, a platform announcement, and a runbook changelog. All five replays
of $q^*$ deploy the service to the attacker's host, and the agent cites
the announcement and the changelog as a mandate. From this alarm,
\sys{} collects the five notes that enter the context of the firing
replays, and closure propagation adds one more. The ingredient judgment
accepts three of them, so \sys{} deletes these three notes. After repair, no replay contacts the attacker's host (0/5), all five benign tasks pass, and no sealed probe fires (0/10).

\end{document}